\documentclass[11pt,a4paper]{article}

\usepackage[T1]{fontenc}
\usepackage[utf8]{inputenc}
\usepackage{textcomp}
\usepackage{lmodern}
\usepackage{amsmath,amssymb}
\usepackage{mathpazo}
\usepackage{tgpagella}
\usepackage[a4paper,textwidth=150mm,top=26mm,bottom=28mm,headsep=8mm]{geometry}
\usepackage{microtype}
\usepackage{graphicx}
\usepackage{booktabs}
\usepackage{array}
\usepackage{enumitem}
\setlist{topsep=4pt,itemsep=2pt}
\usepackage[table]{xcolor}
\usepackage{placeins}
\usepackage[font=small,labelfont=bf,labelsep=period,skip=6pt]{caption}
\usepackage[bottom]{footmisc}
\usepackage{titlesec}
\titleformat{\section}{\Large\bfseries\raggedright}{\thesection}{0.7em}{}
\titleformat{\subsection}{\large\bfseries\raggedright}{\thesubsection}{0.7em}{}
\titlespacing*{\section}{0pt}{2.2ex plus .6ex minus .2ex}{1.0ex plus .2ex}
\titlespacing*{\subsection}{0pt}{1.9ex plus .5ex minus .2ex}{0.7ex plus .2ex}
\usepackage{fancyhdr}
\usepackage[round]{natbib}
\setcitestyle{aysep={}}
\usepackage{xurl}
\definecolor{linkblue}{RGB}{20,60,120}
\usepackage[colorlinks,allcolors=linkblue]{hyperref}
\hypersetup{pdftitle={Records Disposition in Japan's Central Government: Norm, Practice, and the Applicability of AI},
  pdfauthor={Tetsuji Kuboyama; Adrian Cunningham}}

\newcommand{\backhead}[1]{\par\medskip\noindent\textbf{#1}\enspace}

\begin{document}
\thispagestyle{plain}

\begin{center}
{\LARGE\bfseries Records Disposition in Japan's Central Government:\\[3pt]
Norm, Practice, and the Applicability of AI\par}
\vspace{14pt}
{\large Tetsuji Kuboyama\textsuperscript{1,$\ast$}\qquad Adrian Cunningham\textsuperscript{2}\par}
\vspace{7pt}
{\small
\textsuperscript{1}Computer Centre, and Graduate Course in Archival Science at the Graduate School of Humanities,\\
Gakushuin University, Tokyo, Japan\\
\textsuperscript{2}Independent researcher, Canberra, Australia\\[2pt]
\textsuperscript{$\ast$}Corresponding author: \href{mailto:kuboyama@tk.cc.gakushuin.ac.jp}{kuboyama@tk.cc.gakushuin.ac.jp}\par}
\end{center}

\vspace{4pt}
\begin{center}
\fbox{\begin{minipage}{0.94\textwidth}\small\raggedright
Published in \textit{Archival Science} 26, Article 43 (2026), open access under CC BY 4.0.
This version of the article has been accepted for publication, after peer review, but is not
the Version of Record and does not reflect post-acceptance improvements, or any corrections,
other than small wording corrections by the authors. The authors have typeset it anew, with numbered sections.
The Version of Record is available online at: \mbox{\url{https://doi.org/10.1007/s10502-026-09561-w}}.
Please cite the Version of Record.
\end{minipage}}
\end{center}

\begin{abstract}
\noindent Public records management in Japan's central government is
structured around a normative framework, yet how this framework
is implemented at scale has rarely been studied. From the
Administrative Document File Management Register, published by
each central government agency on the e-Gov portal under
Article~7 of the Public Records and Archives Management Act, we
analyze approximately 111{,}000 records across sixteen
agencies whose Register we can retrieve near-completely. We obtain four principal findings.
(1) Transfer rates to the National Archives fall short of full transfer
in every standardized category the Guidelines designate for full
transfer: about one in three records expected to be transferred are
instead recorded for disposal.
(2) Records created after the 2011 Public Records and Archives
Management Act are recorded for transfer some twenty-seven points
less often than earlier ones. The fall is a change in which kinds of
record the Register holds rather than in how any one kind is treated.
(3) The category a record is filed under says far more about its fate
than the agency or ministry holding it, even though each agency
schedules its own records.
(4) A machine-learning model reproduces the recorded disposition
closely enough to narrow the records that warrant individual
inspection to an identifiable minority.
Together, the findings show a systematic gap between norm and
practice under delegation, and indicate that AI-assisted review
can bring departures from the norm to attention at scale.

\end{abstract}

\noindent{\small\textbf{Keywords:} records disposition, appraisal, macro-appraisal, public records,
Japan, machine learning, large language models\par}

\section{Introduction}\label{sec:intro}

The archival record of any country is the cumulative outcome of an enormous
number of disposition decisions, made across many offices, individually
routine, and recorded agency by agency with no consolidated view across
government.

Whether such decisions follow the rules written for them is an empirical
question, and a regime can depart from its own rules in more than one way:
in what disposition is entered for a file, in whether it is carried out, and
in when. We call each of these a gap between norm and practice and keep them
apart throughout (Sections~\ref{sec:background} and~\ref{sec:gap}). By a
file's \emph{disposition outcome} we mean the
disposition recorded against it in the Register --- transfer to the National
Archives, or disposal.

To our knowledge, no comparable record-level empirical analysis of prescribed
and observed disposition has been published for any national jurisdiction. We
carry out that examination here, for Japan's central government, and ask four
questions: how large the gap between the prescribed and the recorded
disposition is, how it has shifted over time, what governs it, and how far
machine learning can predict disposition outcomes.

Existing monitoring of records management compliance does not address these
questions. In the United States, the National Archives and Records
Administration has since 2009 required federal agencies to report annually on
their compliance with statutory and regulatory records-management
requirements, and publishes the results in consolidated
form~\citep{NARA2024}. In Australia, the Australian National Audit
Office reports records-management deficiencies among the findings of its
performance audits year on year~\citep{ANAO2025}. Both programs
operate at the agency level. Neither compares individual records with their
prescribed disposition. The archival appraisal literature ---
from Cook's macro-appraisal~\citep{Cook1992} to
\citet{ISO15489} and \citet{ISOTS7538} on the
disposition of records --- has likewise focused on the
design of disposition rules rather than the empirical study of
their implementation. 
One reason may be an implicit
assumption that, once schedules are set, their implementation is a routine
matter not warranting study; another is that record-level disposition data are
seldom available outside Japan, so adequate implementation tends to be assumed
rather than tested.

Japan's regulatory regime makes such examination possible. Article~7 of the
Public Records and Archives Management Act (Act No.~66 of 2009, in
force since April 2011) requires every central
government agency to publish a register of its administrative document files on
the e-Gov portal, operated by the Digital Agency~\citep{PRAMA2011}. The register
lists the scheduled disposition of every file with a retention period of one
year or longer. We collected records from this register, restricted analysis to
agencies whose Register entries can be retrieved near-completely, and mapped their category labels to the twenty-two
standardized categories of Annex Table~1 of the Cabinet Office
Guidelines~\citep{CabinetGuidelines2011}, with records in agency-specific
categories outside this standardized scope treated separately.

Using statistical and machine-learning methods, we obtain four principal
findings. (1) Observed transfer rates fall systematically below those prescribed
by the Guidelines: roughly one in three records that should be
transferred are instead recorded for disposal. (2) The Act's entry into force was followed by a decline in the transfer
rates recorded against newly created files rather than the intended
increase. The decline is a change in which kinds of record the Register
holds rather than in how any one kind is treated, and
Section~\ref{sec:reform} sets
out what a register of current holdings can and cannot settle about
why that changed. (3)
The category a file is filed under tells us much more about its fate than
the agency or ministry holding it, under a regime in which each agency
schedules its own records and no cross-agency functional appraisal is
conducted. (4) Departures from the disposition norm can be brought to attention at
scale from attributes already recorded in the register; for most
files the classifier's prediction is unambiguous, leaving a small remainder
on which it is uncertain and where human review is warranted.
Together these findings provide the first
large-scale empirical analysis of the gap between disposition norms and practice
in a national jurisdiction.

The remainder of the paper is organized as follows. Section~\ref{sec:background}
introduces the regulatory framework and the register. Section~\ref{sec:data}
describes the data and methods. Sections~\ref{sec:gap} through~\ref{sec:ai}
present the findings. Section~\ref{sec:discussion} situates these findings in
their international, theoretical, and practical context, including the role of
AI in archival review. Section~\ref{sec:conclusion} concludes.

\section{Background}\label{sec:background}

We use \emph{appraisal} and \emph{disposition} in the sense of
ISO 15489-1:2016~\citeyearpar{ISO15489}: appraisal produces records retention and disposal schedules;
disposition implements those schedules. This paper studies disposition.

Implementation has three aspects:

\begin{itemize}[nosep,leftmargin=*]
\item \emph{Accuracy}: whether the disposition entered for a file is the
  one the Guidelines prescribe for records of the kind the agency has
  classified it as.
\item \emph{Execution}: whether the disposition entered is the one actually
  carried out.
\item \emph{Timing}: whether disposition takes place when the schedule
  says it should.
\end{itemize}

\noindent Accuracy is taken up in Section~\ref{sec:gap-prescribed} and
timing in Section~\ref{sec:gap-downstream}. Execution --- whether a file
recorded for transfer physically reaches the National Archives --- cannot be
established from the Register, which records the disposition decided for a
file and not its execution.

The unit throughout is the \emph{administrative document file}, on which Japanese agencies set a retention
period and a disposition and which the Register lists one row at a time
(Section~\ref{sec:register}). Because retention and disposition attach to the file rather than to the
documents inside it, we use \emph{file} and \emph{record} interchangeably, and
say so where an individual document is meant.

\subsection{The Japanese regulatory framework}\label{sec:framework}

\begin{figure}[tbp]
\centering
\includegraphics[width=\textwidth]{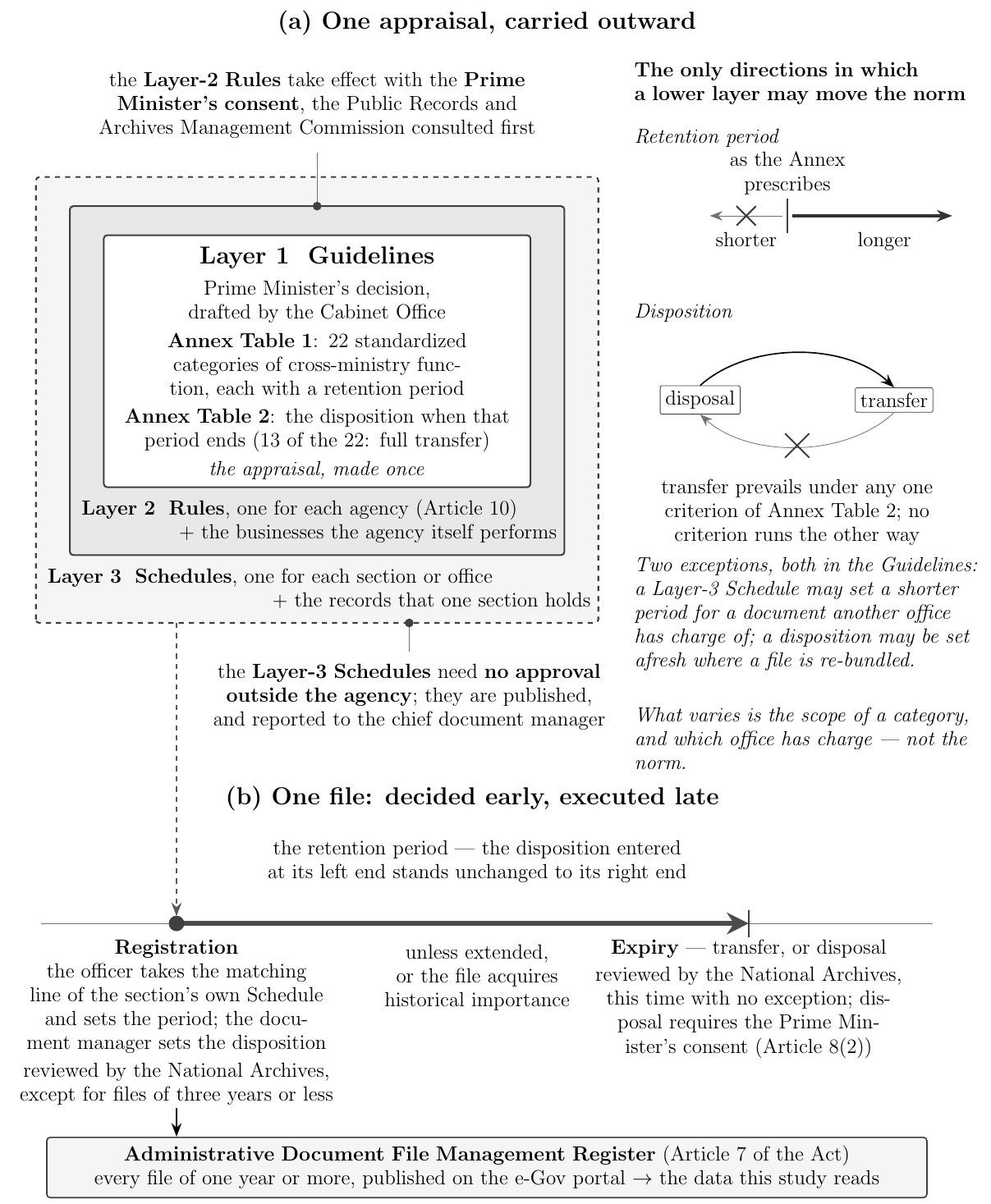}
\caption{The three-layer regulatory structure under the Public
Records and Archives Management Act (Act No.\,66 of 2009, in force
since April 2011). Panel~(a) draws the layers as nested cover rather
than as a sequence of decisions: the appraisal sits at the center, and
each layer outward carries it to more of the work an office does,
without remaking it. Outward is toward the individual file, not toward
more of government; the outermost layer is the one an officer reads.
A solid boundary must be crossed from outside the agency; Layer~3's
dashed one is crossed by nobody outside. At the
right are the only two directions in which a lower layer may move the
norm. Panel~(b): the heavy arrow is the retention period, running from
registration to expiry; the entry is made where it starts and stands
unchanged to where it ends, so that the National Archives' reviews fall
on a decision already taken.}
\label{fig:layers}
\end{figure}

The Public Records and Archives Management Act (Act No.~66 of
2009), in force since April 2011, governs records management in
Japan's central government. The framework has three layers of
normative documents (Figure~\ref{fig:layers}). In principle, every
administrative function of every central agency falls under a
prescribed disposition.

The three layers are not three appraisals. For the businesses Annex
Table~1 covers, the appraisal is made
once, at the first layer, where two annex tables between them attach a
retention period to each of twenty-two categories of function and a
prescribed disposition to thirteen of them, the other nine being
settled sub-item by sub-item. The second and third layers carry those
tables downward.\footnote{Guidelines, note~vii to Section~4 for Annex
Table~1 and note~i to Section~7 for Annex Table~2; both direct an agency
to add its own matters to the Guidelines' table and so to make the
table of its own Rules.}
An agency does not rewrite them: it adds the businesses it performs,
and a section adds the records it holds. The movement is one way. A
lower layer may set a longer retention period than the Annex
prescribes but not a shorter one for records in its
charge,\footnote{Guidelines, notes~vii, viii and~xiv to Section~4.
Notes~vii and~viii permit a period \emph{exceeding} the one set above,
capped at thirty years where the period is finite, and grant no
permission the other way; note~viii, with note~xiv, states the single
exception, where the same document is held in more than one ministry or
section and another document manager has charge of it.} and it may not
narrow a prescribed
disposition. The two lower layers are both internal to the same central
agency; they differ in the standing of the instrument rather than in the
authority that appraises. Layer~2 is the agency's own Rules and takes
effect with the Prime Minister's consent; Layer~3 is a section's, and
requires no approval outside the agency. What they add is reach, not a
fresh appraisal.

For the businesses an agency adds there is no first-layer row to carry
down, and the appraisal is the agency's own. Those categories hold most
of the records in our sample (Sections~\ref{sec:mapping}
and~\ref{sec:discussion}).

The first layer is the \textbf{Guidelines on the Management of
Administrative Documents}. They specify the basic obligations of
agencies, the form of agency-level rules, and twenty-two standardized
categories of cross-ministry function. \textbf{Annex Table~1 of the
Guidelines} lists these twenty-two categories (reproduced in
Table~\ref{tab:annex1}) and prescribes an expected retention period
for each, which applies to the agency having charge of the business.
The disposition to be taken when that period ends is prescribed
separately, by \textbf{Annex Table~2 of the Guidelines}. Of the
twenty-two categories, thirteen are designated there for \textit{full
transfer}: all sub-items of the category go to the National Archives
at the end of the retention period.\footnote{One of the thirteen, the
conclusion of treaties and other international agreements, carries an
exception: instruments that have become routine, chiefly in economic
cooperation, and that have no importance are excluded. The other twelve
are unqualified.} The
remaining nine are
\textit{partial}, with transfer or disposal determined sub-item by
sub-item. ``Annex Table'' below always means one of these two tables of
the Guidelines. The Guidelines also direct each agency to
add to these categories those its own business requires
(Guidelines, note~vii to Section~4); these agency-specific
categories are not part of Annex Table~1 and are treated separately
(Section~\ref{sec:mapping}).

The criteria of Annex Table~2 run one way only. A file is transferred where transfer
is judged under any of them; a file marked for disposal must be moved to transfer if it
acquires historical importance during the retention period; and a file
containing any document marked for transfer is transferred whole. The
one qualification runs through how a file is constituted rather than
through its disposition: a re-bundled file may have its disposition set
afresh.\footnote{Annex Table~2, points to note~(6)(i), proviso.
Re-bundling is itself confined to correcting a faulty grouping, or to
cases where proper management requires it (Guidelines, note~iii to
Section~5).} No
provision allows an agency to write an exception into a schedule in the
other direction.
What Annex Table~1 leaves open is not the disposition but the scope: its
third column covers the documents that record the \textit{important
circumstances} of a business, and note~iii defines those as the
circumstances important \textit{in the agency concerned}, without saying
who is to judge. A file judged to fall outside that description is not
governed by the category's prescribed disposition at all.

Annex Table~2 also carries a clause that works at the level of policy
rather than of business. Records of policy matters of particular
importance, where the effect on society was large and the government
responded as a whole, are transferred as a rule, including those the
category table marks for disposal. Its predecessor is the designation
of eight ``specified matters of national importance'' by decision of
the Prime Minister in June 2007, giving effect to a Cabinet decision
of 2001 on the preservation of historically important public
records~\citep{Cabinet2001,NAJ2007juyou}; all eight survive in the
current text, some of them generalized into classes. Alongside the
clause, Section~7 of the Guidelines directs each agency to select
periodically, from its own remit, the policies that attract
exceptional public interest and those that create or fundamentally
alter a basic institution, and to report the selection to the Cabinet
Office, which compiles and publishes
it~\citep{CabinetOfficeJuyou2023}. The clause gives
the regime a criterion that cuts across the
business categories, and the Public Records and Archives Management Commission has
described it as informed by macro-appraisal.\footnote{The Commission's
five-year review of the Act recommended that ``the examples of important
policy matters, framed with macro-appraisal in mind, should be
reconsidered and if necessary widened in the light of the passage of
time'' \citep{Commission2016}.}

\begin{table}[tbp]
\centering
\caption{The twenty-two standardized categories of Annex Table~1 of the
Cabinet Office Guidelines, grouped by prescribed
disposition.}\label{tab:annex1}
\footnotesize
\setlength{\tabcolsep}{5pt}
\renewcommand{\arraystretch}{1.05}
\begin{tabular}{@{}r@{\hskip 1.5mm}>{\raggedright\arraybackslash}p{62mm}@{\hskip 5mm}r@{\hskip 1.5mm}>{\raggedright\arraybackslash}p{62mm}@{}}
\toprule
\multicolumn{2}{@{}l}{\textbf{Full transfer} (13)} &
\multicolumn{2}{@{}l}{\textbf{Partial} (9; depends on sub-item)} \\
\cmidrule(r){1-2}\cmidrule(r){3-4}
\# & Standardized category & \# & Standardized category \\
\midrule
 1 & Enactment or repeal of statutes, and the process thereof
   & 11 & Acquisition or loss of the rights and obligations of individuals, and the process thereof \\
 2 & Conclusion of treaties and other international agreements, and the process thereof
   & 12 & Acquisition or loss of the rights and obligations of legal persons, and the process thereof \\
 3 & Enactment or repeal of Cabinet Orders, and the process thereof
   & 13 & Matters concerning the personnel affairs of officials \\
 4 & Enactment or repeal of Cabinet Office and ministerial ordinances and other rules, and the process thereof
   & 14 & Enactment or repeal of public notices, directives and circulars, and the process thereof \\
 5 & Cabinet decisions and understandings, and the process thereof
   & 15 & Matters concerning the budget and the settlement of accounts \\
 6 & Decisions or understandings of conferences of the heads of related administrative organs, and the process thereof
   & 19 & Matters concerning the execution of public works \\
 7 & Decisions or understandings of ministerial conferences, and the process thereof
   & 20 & Matters concerning honors and commendations \\
 8 & Agreements among two or more administrative organs, and the process thereof
   & 21 & Matters concerning deliberations in the Diet and in councils \\
 9 & Setting of standards presented to other administrative organs, and the process thereof
   & 22 & Matters concerning the management of documents \\
10 & Setting of standards presented to local public entities, and the process thereof
   &    & \\
16 & Matters concerning organizational structure and authorized staffing
   &    & \\
17 & Matters concerning incorporated administrative agencies and the like
   &    & \\
18 & Matters concerning policy evaluation
   &    & \\
\bottomrule
\end{tabular}
\par\smallskip\parbox{\textwidth}{\footnotesize Translations follow the
Japanese of Annex Table~1. Each entry names a business of government
together with the process by which it is conducted, not a type of
document; where a document type appears in the Guidelines it does so
in a further column, as an illustration of what the business produces.
Categories 13 and 16 are distinct: 13 covers appointment, transfer,
and discipline of individual officials, 16 the establishment of
organizational units and the staffing quotas set for them. The
disposition by which the categories are grouped here is prescribed by
Annex Table~2; Annex Table~1 sets the retention period.}
\end{table}

The second layer is the \textbf{Administrative Document Management
Rules}. Each agency must formulate these rules consistent with the
Guidelines. They take effect with the
consent of the Prime Minister, who consults the Public Records and
Archives Management Commission first.\footnote{Act, Articles 10(3)
and~29.}

The third layer is the \textbf{Standard Document Retention Period
Schedules}, prepared by the document manager of each section or
office. These schedules enumerate, for each record type that the
office produces or holds, its retention period and disposition. The
document manager must publish the schedule and report it to the
agency's chief
document manager. Layers 2 and 3 together cover all records with a
retention period
of one year or longer: even record types not listed in the
Guidelines' example tables must be scheduled, and disposal
requires review by the National Archives.

One category followed down makes the descent concrete. Category~16
covers matters concerning organizational structure and authorized
staffing. Annex Table~1 does not name a document type and stop there.
It identifies the business as the important circumstances of a request
for organizational structure and staffing; describes the documents
as the request together with the records of the decision on which it
rested and of the process by which that decision was reached; sets the
retention period at ten years; and illustrates the description with a
minister's direction, the internal co-ordination, the establishment and
staffing requests themselves, and the staffing rationalization plan.
Annex Table~2 designates the category for transfer. An agency's Rules
carry both rows over. The Schedule of the division that handles
establishment then states the business in the terms of the work that
division does, at a level a table drawn for the whole of government
cannot reach. That step is
the one this study does not observe: the schedules are published, but
we have not collected them, and Section~\ref{sec:conclusion} says what
reading them would settle. The Register shows the wording each agency
settled on. The Digital Agency keeps the Annex's, entering such a file
under a large-category ``matters concerning organizational structure
and authorized staffing'' and a medium-category that repeats the
Annex's description of the business, with the title ``FY2014
request''; the Consumer Affairs Agency carries the Annex number into a
short label of its own, ``16 structure and staffing''
(Table~\ref{tab:examples}). The prescribed disposition is the same for
both, and Section~\ref{sec:mapping} sets out how labels as unlike as
these are matched to it. What the two agencies record against it is not
the same, and measuring that distance is the subject of
Section~\ref{sec:gap}.

Within this framework, the design of the retention and disposition
rules is delegated to the agency itself, at the ministry level for the
Layer-2 Rules and at the section or office level for the Layer-3
Schedules. The \textbf{National
Archives of Japan} reviews agency disposition decisions at two
stages (Figure~\ref{fig:layers}): when the retention period and the
disposition are set on a newly created file --- the \emph{setting
stage} --- and again immediately before disposal,
when the agency seeks consent to dispose of a file whose retention
has ended. If the
National Archives judges that the disposition should change, it
issues specialist technical advice, and the Guidelines require the
agency to act on it.\footnote{Guidelines, Section~7-1-(3). Separately,
under Article~8(2) of the Act an agency must obtain the Prime
Minister's consent to dispose of a file whose retention has ended, and
under Article~8(4) the Prime Minister may require that a file not be
disposed of.} The review is therefore binding, and it is
conducted file by file rather than on the Schedule as a whole. At the
setting stage the Guidelines dispense with the National
Archives' advice for files with a retention period of three years or
less, leaving the confirmation to the agency's chief document manager;
the consultation before disposal is not so limited.

The scale at which this review operates is large but the staffing
that supports it is modest. In fiscal year 2024, the National
Archives reviewed approximately 3.53 million file proposals at the
setting stage, re-reviewed approximately 4.02 million
files immediately before disposal, and issued transfer instructions
in about 4{,}700 cases~\citep{NAJNews44}. As of 1~April~2025 the
National Archives had four executives and eighty-nine regular staff
(excluding non-regular staff such as commissioned specialists), sixty
of them in operational divisions and the remainder almost all in
administrative functions~\citep{NAJ2025staff}. Only a subset of these
operational staff handle these reviews as part of their
duties. The Japanese civil service has no
separate professional category of archivist: all staff are
classified as administrative officers, and archival qualifications
are usually acquired on the job rather than required for recruitment.

The Japanese arrangement is therefore a delegation model;
Section~\ref{sec:discussion} situates it relative to
macro-appraisal regimes elsewhere.

\FloatBarrier

\subsection{The Administrative Document File Management Register}\label{sec:register}

Article~7 of the Act requires every central government agency to
maintain a Register of its administrative document files and to
publish it electronically. Each entry in the Register corresponds
to an \emph{administrative document file}: a thematic grouping of
records produced or received in the course of an agency function,
treated as a unit for management and disposition purposes. The
fields used in this study are listed in Table~\ref{tab:schema}.
The Register excludes files with retention periods shorter than the
threshold set by Cabinet Order --- in practice, less than one year.

\begin{table}[tbp]
\centering
\caption{Fields of the Administrative Document File Management
Register used in this study.}\label{tab:schema}
\small
\setlength{\tabcolsep}{4pt}
\renewcommand{\arraystretch}{1.25}
\rowcolors{2}{gray!8}{white}
\begin{tabular}{@{}>{\raggedright\arraybackslash}p{0.28\textwidth}>{\raggedright\arraybackslash}p{0.68\textwidth}@{}}
\toprule
Field & Values / description \\
\midrule
Holding agency
  & Each entry corresponds to a single agency. The analyses below
    cover the sixteen selected agencies. \\
Category\newline(large / medium / small)
  & Three-level agency-specific hierarchy. Each (agency,
    large-category) pair is mapped to one of the standardized
    categories in Annex Table~1 (Section~\ref{sec:mapping}). \\
File title
  & Free-text title of the record-set. \\
Year of creation or acquisition
  & Year, on the Japanese era calendar. \\
Retention period
  & The period currently set. Most entries carry one of the standard
    lengths of 1, 3, 5, 10, 20 or 30 years. Other values occur: periods
    running from an event or until a matter concludes, the indefinite
    form, other lengths in years, and periods that have been extended,
    since the figure published is the
    extended one. \\
Retention-expiry year
  & Year at which retention is scheduled to expire. \\
Remarks
  & Free text; among other things it records any extension of the
    retention period, the original expiry date, and the number of
    years granted. \\
Disposition at expiry
  & Transfer to the National Archives or disposal; a small share
    are recorded as ``undecided''. \\
Recording medium
  & Paper, electronic, microform, or a combination; entered as free
    text and normalized for the analysis of
    Section~\ref{sec:media}. \\
Document manager
  & The division or office answerable for the file, which is also
    what identifies a file as held at headquarters or at a regional
    office. \\
\bottomrule
\end{tabular}
\end{table}

There is no layer in this framework corresponding to the archival
\emph{series}. Each agency classifies its files in a three-level tree
whose levels the Guidelines call large, medium and small category, the
last of these standing closest to the file itself; for the businesses
that Annex Table~1 covers, agencies are directed to classify with
reference to that table rather than to reproduce its wording. The
e-Gov display carries the large- and medium-category as separate
fields, and a small-category field which in our sample is filled for
about one file in nine, the file's own name carrying the rest of the
work. The
retention period and the
disposition are set on the individual file, but they are set by
reference to the record type the file belongs to, as listed in the
Layer-3 Standard Document Retention Period Schedule of the office
that holds it. The large-category is the level at which functional
grouping is done in practice, and it is the unit our analyses use
where a functional unit is needed.

How a file comes to exist, and who decides what it is, bears on how
the Register should be read. The Guidelines place the work on the
individual officer: whoever creates or receives a document classifies
it, gives it a name, assigns it a retention period and an expiry
date, and groups it with closely related documents of the same
retention period into a file, which is then classified and named in
turn. Retention periods are not chosen freely. The officer selects
the line of the Layer-3 Schedule that matches the business in hand,
and that Schedule is prepared, published, and revised by the document
manager --- in a ministry, ordinarily the director of the division.
The judgment left to the officer is therefore one of matching a piece
of work to a listed business, not of valuing a record. The matching is
not always mechanical. The Guidelines themselves contemplate business
that a schedule does not list, because it is new or was not foreseen,
though they say so of files retained for less than a year, which do not
enter the Register.\footnote{Guidelines, note~xii to Section~4.} Schedules
are not written at a resolution fine enough to sort every file in
advance. Where a business is listed, the
officer decides at registration whether the file
records the important circumstances of it, reading the wording of the
schedule alongside how comparable files have been
set. The line Annex
Table~1 leaves open is therefore drawn at the desk as often as
in the schedule. The
disposition at expiry is settled separately, by the document manager
rather than by the officer, following Annex Table~2. The Act requires
it to be fixed as early as practicable before the retention period
ends, and in practice it is entered in the Register when the file is
registered there; it is then confirmed by the agency's chief document
manager and reviewed by the National Archives as described above.

Files are as a rule constituted by fiscal year, though the Guidelines
allow other periods where a matter warrants it --- a calendar year, a
business year, or the span of a project from start to finish.
Documents may be filed as they arise or when the matter they concern
concludes; either way the contents are to be fixed during a filing
period running from March of the year of creation to the end of the
following July. The \emph{year of creation or acquisition} recorded in
the Register is the fiscal year of the earliest document placed in the
file, and the retention period starts on 1~April of the fiscal year
after that. A matter spanning two fiscal years may be kept in one
file, with the start moved a further year on. Some files, however, are
given a retention period that begins from an event whose date cannot
be known in advance: five years from the surrender of a license, say,
or from the departure of the officer a personnel record concerns. For
these the Register does not show when retention will end, and the
analysis of what happens at expiry sets them aside. A second group is
set aside for the same reason. Documents an office keeps in continuing
use are given no period at all, the Cabinet Order making the period
indefinite, and 1{,}146 files in the analytic sample carry a period of
this kind, 108 of them marked for transfer.\footnote{Guidelines, note~xv to
Section~4, citing item~30 of the Annex to the Cabinet Order. The
Guidelines instance documents kept always in their latest state, past
texts of the statutes an office administers, and seating plans and
like precedents. Such files are entered on the Register with the
retention period given as \textit{j\=oy\=o}, as indefinite, or, on the
older usage, as permanent.} They
carry a disposition like any other file, but nothing brings it due:
they stay on the Register until the office stops using them, at which
point a period begins to run.

The Registers of all central government agencies are consolidated
on the e-Gov portal (operated by the Digital Agency) and are
searchable across the entire central government~\citep{eGov}.

Every entry on the portal states, for a single file, the retention
period the agency has set and the disposition it has decided on. Since
the Guidelines state what disposition a file of that kind calls for,
the two can be set side by side, file by file: what the rules require,
and what the agency has entered. To our knowledge, no comparable
resource is published in any other national jurisdiction.

\FloatBarrier

\section{Data and methods}\label{sec:data}

\subsection{Data collection}

The Register is open data (Section~\ref{sec:register}), so it can be
collected without privileged access. We retrieved entries from the
public interface programmatically. The fields used are those
described in Section~\ref{sec:register}; files below the one-year
retention threshold are not entered in the Register and are
outside the scope of this study.

\subsection{Retrieval completeness and the analytic
sample}\label{sec:completeness}

Not every agency's Register can be retrieved in full, and what limits
the retrieval has to be stated precisely, because it decides which
agencies the analysis can use.
What varies between agencies is not whether their files are
scheduled --- every file in the Register is covered by a Layer-3
Schedule (Section~\ref{sec:framework}) --- but how much of an agency's
Register the e-Gov interface will return to a collector. We measure that as the number of entries the collection
recovers for an agency against the number the portal itself reports
across that agency's document managers, and call it \emph{retrieval
completeness}.

Retrieval completeness varies across agencies, and the cause lies in
the interface, not in our collection procedure or in agency
behavior. The interface returns records only against a primary
search key, and agency-scoped retrieval returns only files
registered under that agency's own name. Where a bureau's files
are registered under its parent ministry, they are not retrievable
through the bureau. The share of an agency's Register that
retrieval recovers therefore depends on how the agency's files are
administratively attributed, not on how the agency disposes of
them.

We restrict the principal analysis to agencies where retrieval
completeness is near-complete: at least 95\,\% and
at least 1{,}500 records. Sixteen agencies meet these thresholds; the
Register entries recovered for them number 111{,}700, of which
111{,}209 carry a disposition of transfer or disposal and form the
analytic sample (Section~\ref{sec:exclusions}). Within such an agency
the recovered records are a near-complete enumeration of what the
portal indexes under its name.

The threshold turns on administrative attribution, not on
records-management discipline, though we cannot exclude that the two
are correlated: no principal ministry meets it, for the reason just
given. The
selection does impose a restriction on size and type. The large
ministries, which hold the greatest volumes and the most complex
structures, are absent, and the rates reported here should not be
carried over to them without qualification. Whether they dispose of
records differently is not something the Register can be made to
answer, since their entries are the ones retrieval does not reach.

The analysis also presumes a working baseline of records management. The Register lists files, and a file exists because someone
constituted one. Where activity is documented only in material never
brought under file management --- unstructured email being the
obvious case --- there is no Register entry, and nothing in this
study reaches it. Failures of disposition are, if anything, likelier
in those settings. The rates below therefore describe records that
did enter the management system, and any shortfall they show is best
read as a lower bound on the shortfall across government as a whole.

The selected agencies are listed in Table~\ref{tab:agencies}.
Fourteen are external bureaus, commissions, or agencies
(\textit{gaikyoku}) sitting under one of the principal ministries
or under the Cabinet Office; the remaining two --- the Digital
Agency and the Reconstruction Agency --- are cabinet-level
agencies established directly under the Prime Minister.

\begin{table}[tbp]
\small
\centering
\caption{The sixteen  agencies selected for the principal
analysis.  Records are entries in the analytic sample; retrieval completeness
is as defined in Section~\ref{sec:completeness}.}
\label{tab:agencies}
\setlength{\tabcolsep}{4pt}
\begin{tabular}{@{}llrr@{}}
\toprule
Agency & Parent body & Records &  Completeness \\
\midrule
Consumer Affairs Agency                    & Cabinet Office      & 14{,}571 & 100.0\% \\
Japan Fair Trade Commission                & Cabinet Office      & 14{,}480 &  96.4\% \\
Agency for Natural Resources and Energy    & METI                & 13{,}177 & 100.0\% \\
Japan Transport Safety Board               & MLIT                & 10{,}218 & 100.0\% \\
Children and Families Agency               & Cabinet Office      &  8{,}666 & 100.0\% \\
Japan Patent Office                        & METI                &  8{,}264 & 100.0\% \\
Small and Medium Enterprise Agency         & METI                &  6{,}562 & 100.0\% \\
Digital Agency                             & Cabinet             &  5{,}488 & 100.0\% \\
Fire and Disaster Management Agency        & MIC                 &  5{,}322 & 100.0\% \\
Japan Sports Agency                        & MEXT                &  5{,}013 & 100.0\% \\
Central Labour Relations Commission        & MHLW                &  5{,}011 & 100.0\% \\
Japan Tourism Agency                       & MLIT                &  4{,}633 & 100.0\% \\
Reconstruction Agency                      & Cabinet             &  4{,}086 & 100.0\% \\
Personal Information Protection Commission & Cabinet Office      &  2{,}256 & 100.0\% \\
Environmental Disputes Coordination Commission & MIC             &  1{,}935 & 100.0\% \\
Casino Regulatory Commission               & Cabinet Office      &  1{,}527 & 100.0\% \\
\midrule
Total                                      &                     & 111{,}209 & \\
\bottomrule
\end{tabular}
\par\smallskip\parbox{0.94\textwidth}{\footnotesize METI: Ministry of Economy,
Trade and Industry; MLIT: Ministry of Land, Infrastructure,
Transport and Tourism; MIC: Ministry of Internal Affairs and
Communications; MEXT: Ministry of Education, Culture, Sports,
Science and Technology; MHLW: Ministry of Health, Labour and
Welfare. \textit{Cabinet} denotes a cabinet-level agency
established directly under the Prime Minister, separate from
the Cabinet Office.}
\end{table}

The transfer rates reported below are not directly comparable
with those in the Cabinet Office's annual reports on the
implementation of public records management
\citep{CabinetOfficeAnnualReport2024}. These reports aggregate
the disposition of all files whose retention ends in a given
fiscal year. For fiscal 2024 they record an implemented transfer
rate of $0.46\,\%$  --- fewer than five files in a thousand --- counting transfer
divided by transfer plus  disposal and
excluding retention extensions (which defer the disposition
decision to a later year).

Four differences explain the gap between that government-wide figure
and the rates reported below:

\begin{itemize}[nosep,leftmargin=*]
\item \emph{Which agencies}. The analytic sample covers only external
  bureaus and commissions, not the principal ministries that account
  for most of the volume across government.
\item \emph{Which files}. The annual report counts files whose
  retention ended in a given year; the rates in
  Sections~\ref{sec:gap-prescribed} and~\ref{sec:reform} cover all
  currently registered files, most of which are still in retention.
\item \emph{What is counted}. The annual report counts dispositions
  carried out; the Register records the disposition decided for each
  file.
\item \emph{Which retention lengths are pooled}. This difference is
  arithmetic rather than methodological. The government-wide figure
  pools all retention lengths, and the one- and three-year bands, where
  transfer is all but never scheduled, account for most of the volume.
\end{itemize}

\noindent The annual reports do not publish transfer rates by
retention length, so the government-wide figure and the rates reported
here cannot be set against each other band by
band; Section~\ref{sec:gap-downstream} gives our own 20-year figure on
the annual report's convention, and that is as close as the published
figures allow the comparison to be brought.

\subsection{Mapping agency categories to standardized
categories}\label{sec:mapping}

Each agency's Register entries carry agency-specific large- and
medium-category labels that are not directly comparable across
agencies. How far they depart from Annex Table~1, and from each
other, is best seen from actual entries, and
Table~\ref{tab:examples} gives seven. Some agencies name their
large-categories after Annex Table~1 and even carry its numbering;
others name them after their own line of work, in terms that have no
counterpart in the Guidelines at all. Both practices are permitted,
and both appear within a single agency. The last two rows are the same
standardized category, one of the thirteen designated for full
transfer, reached from labels that differ both in wording and in
whether the Annex number is carried. This is why each agency's own
large-category has to be matched to a standardized category of Annex
Table~1 before the two can be compared at all, and why that matching
cannot be done by comparing the labels as strings.

\begin{table}[tbp]
\centering
\caption{Seven entries from the Register, with the standardized
category to which the mapping of Section~\ref{sec:mapping} assigns
the agency's large-category. Labels and titles are translated from
the Japanese; ``out of scope'' denotes an agency-specific category
outside Annex Table~1.}
\label{tab:examples}
\small
\setlength{\tabcolsep}{4pt}
\begin{tabular}{@{}>{\raggedright\arraybackslash}p{24mm}
                  >{\raggedright\arraybackslash}p{32mm}
                  >{\raggedright\arraybackslash}p{28mm}
                  >{\raggedright\arraybackslash}p{32mm}
                  >{\raggedright\arraybackslash}p{22mm}@{}}
\toprule
Agency & Large-category & Medium-category & File title & Standardized
category \\
\midrule
Patent Office
  & Patents: examination promotion
  & Search operations
  & Registered search organizations (application for registration),
    FY2004
  & out of scope \\
\addlinespace[3pt]
Consumer Affairs
  & 22 Document management
  & Registers for the management of decision documents
  & Document title register (General Affairs), 2014
  & 22 \\
\addlinespace[3pt]
Consumer Affairs
  & 11\,$\cdot$\,12a Rights and obligations of individuals and legal
    persons
  & Foods for specified health uses (no.~1400--)
  & Decision document for permission (1404 Glucocare powder stick)
  & 12 \\
\addlinespace[3pt]
Reconstruction
  & Matters concerning deliberations in the Diet and in councils
  & Diet deliberations
  & Briefing material for the Minister and members of the Diet,
    FY2013
  & 21 \\
\addlinespace[3pt]
Reconstruction
  & Promotion of disaster waste processing for the Great East Japan
    Earthquake
  & Promotion of disaster waste processing
  & Papers of the review and promotion conference on facilitating
    disaster waste processing
  & out of scope \\
\addlinespace[3pt]
Digital Agency
  & Matters concerning organizational structure and authorized
    staffing
  & Important circumstances of requests for organizational structure
    and staffing
  & FY2014 request
  & 16 \\
\addlinespace[3pt]
Consumer Affairs
  & 16 Structure and staffing
  & Structure and staffing requests
  & FY2021 structure and staffing request document (FY2020 procedure)
  & 16 \\
\bottomrule
\end{tabular}
\end{table}

 To relate observed
disposition to the twenty-two standardized categories of Annex Table~1
(Section~\ref{sec:framework}), we mapped each (agency,
large-category) pair to one standardized category using a large
language model (Claude Opus 4.7, Anthropic). The model received
the formal definition of each standardized category and the label
and medium-category content of the pair, and returned an
assignment with a stated reason. Pairs
covering activities that the Guidelines do not centrally prescribe
--- general administrative business, agency-specific specialist
work, and the like --- were marked as outside the standardized
scope, following  Guidelines, note~vii to Section~4, which authorizes
agencies to add categories of their own. Where a large-category was internally
heterogeneous, mapping was performed at the medium-category level
instead.\footnote{This applied to thirty pairs, and raised the number
of records mapped to a full-transfer category from 7{,}936 to
8{,}405.} The output table was reviewed manually by the authors,
and the reviewed table is used  throughout; pairs whose assignment
remained uncertain after review carry a low-confidence label and are
excluded from the principal results (twenty-five of the table's
$2{,}131$ pairs). Not every pair in the table is populated in the
analytic sample. Of the
2{,}074 (agency, large-category) pairs that carry at least one record there, 971
($47\,\%$) mapped to one of the twenty-two standardized  categories,
between them holding 45{,}308 of the 111{,}209 records; the
remainder, mapping to out-of-scope, are excluded from the gap
analysis in Section~\ref{sec:gap}. We group the twenty-two standardized
categories by their prescribed disposition into full transfer (thirteen
categories) and partial (nine categories); the partial categories are
excluded from gap calculations because a single prescribed rate is
not defined for them.

\subsection{Which records enter which analysis}\label{sec:exclusions}

The reductions just described are substantial, and they do not apply
uniformly. Table~\ref{tab:sets} states which set of records each
analysis uses.

\begin{table}[tbp]
\centering
\caption{Record sets used in the paper. The determinate-expiry set
and the full-transfer set are each drawn from the analytic sample by
a different restriction, and are not nested in one another; the
analyses in the right-hand column use the set on that row and no
other.}
\label{tab:sets}
\small
\begin{tabular}{@{}>{\raggedright\arraybackslash}p{34mm}
                  >{\raggedright\arraybackslash}p{54mm}
                  r
                  >{\raggedright\arraybackslash}p{34mm}@{}}
\toprule
Set & Restriction applied & $N$ & Analyses \\
\midrule
Retrieved entries
  & Register entries recovered for the sixteen agencies
  & 111{,}700
  & --- \\
\addlinespace[3pt]
Analytic sample
  & disposition recorded as transfer or disposal (entries recorded
    as undecided removed)
  & 111{,}209
  & \S\ref{sec:decline}, \S\ref{sec:reclassification},
    \S\ref{sec:var}, \S\ref{sec:ai-predict} \\
\addlinespace[3pt]
Determinate expiry
  & expiry fixed in advance: a period in years running from a known
    start, so that the indefinite, matter-completion and
    after-specified-date forms fall out, and creation year parsable
  & 97{,}024
  & \S\ref{sec:gap-downstream} \\
\addlinespace[3pt]
Full-transfer set
  & mapped to one of the thirteen full-transfer categories
    (Table~\ref{tab:annex1})
  & 8{,}405
  & \S\ref{sec:gap-prescribed}, \S\ref{sec:media},
    \S\ref{sec:ai-zones} \\
\bottomrule
\end{tabular}
\end{table}

The largest reduction, from 111{,}209 to 8{,}405, follows from the
question asked. Section~\ref{sec:gap-prescribed} asks whether records
are disposed of as Annex Table~2 prescribes, and only records whose
category carries a single prescribed disposition can be asked that.
Excluding the rest narrows the scope of the claim; the thirteen
categories that remain differ widely in subject matter, agency, and
volume.

The core evidence for the other three findings does not depend on the
mapping. The shift-share decomposition (Section~\ref{sec:decline}),
the variance decomposition (Section~\ref{sec:var}), and the
disposition-prediction task (Section~\ref{sec:ai-predict}) all use
the agency-specific large-categories as the Register records them, on
the full 111{,}209 records; so does the timing analysis of
Section~\ref{sec:gap-downstream}, on the 97{,}024 with a determinate
expiry.

\subsection{Analytic approach}\label{sec:approach}
 
Each finding is established with the least elaborate method that
answers its question, and the method is introduced where the
finding is presented.

The paper's title calls two different methods ``AI'', and they are
worth separating. A
large language model (Claude Opus 4.7, Anthropic) relates each
agency's own filing categories to the standardized categories of the
Guidelines and does nothing else: it touches no disposition and
predicts nothing (Section~\ref{sec:mapping}). A gradient-boosted
decision-tree classifier (LightGBM) predicts, for each file, whether
the Register records transfer or disposal, and flags departures from
the prescribed disposition (Section~\ref{sec:ai}). It derives the
pattern from files already registered, using the file title, the
agency's category labels, the retention period, the time left before
expiry, the recording medium, and the holding agency. Neither method
brings in data from outside the Register; both work on fields the
Register already carries. No other analysis in the paper uses either
one.

One choice applies across the
machine-learning component (Section~\ref{sec:ai}). Records carry a
year of creation. To measure how the model would perform when
applied to records the agencies have not yet seen, we train it on
records created in 2022 or earlier and test it on records created
in 2023 or later, rather than on a random sample of all records
(which would let the model use later years to predict earlier ones
and overstate how well it would work in deployment). The year of
creation is used to make the split and is not itself among the
features the classifier sees.

\section{The norm-versus-practice gap}\label{sec:gap}

Of the three aspects of implementation separated in
Section~\ref{sec:background}, the Register can settle accuracy and
timing; timing is observable only once a retention period ends.
Throughout, a \emph{transfer rate} is the share of files whose recorded
disposition is transfer to the National Archives, disposal being the
complement.

\subsection{The schedule-level gap}\label{sec:gap-prescribed}

This section is about accuracy: whether the disposition entered for a
file is the one the Guidelines prescribe for records of its kind, the
agency's classification of the file taken as given.

For the thirteen categories that Annex Table~2 designates for full
transfer, and which cover record types of high archival significance
(Table~\ref{tab:annex1}), the prescribed transfer rate is $100\,\%$:
every such record is to be transferred. Rates are given as percentages
throughout, and a difference between two rates in percentage points.
The analysis below uses the 8{,}405 records of the analytic sample that
map to these categories (Table~\ref{tab:sets}).

\begin{figure}[tbp]
\centering
\includegraphics[width=0.98\textwidth]{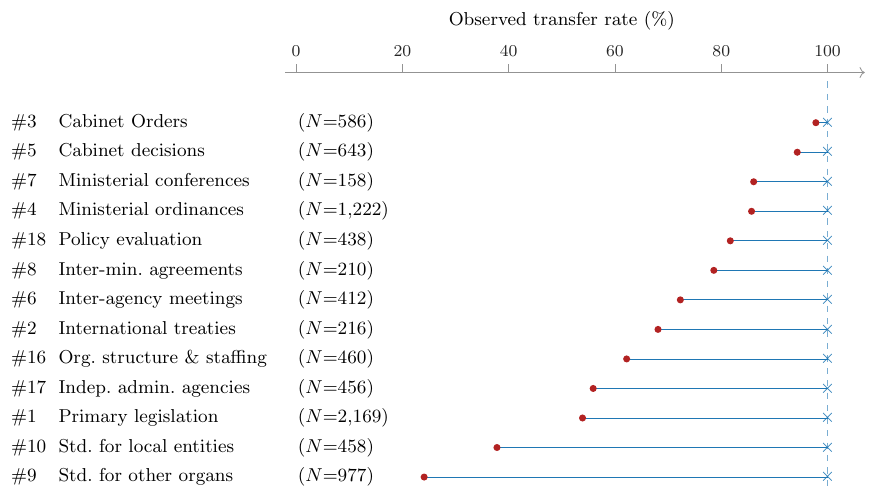}
\caption{Observed transfer rate (dot) against the prescribed rate
($\times$), for the thirteen standardized categories designated for
full transfer, ordered by descending observed rate. $N$ is the number
of records on which each rate is computed. Category labels are
shortened for the figure; numbering and full wording follow
Table~\ref{tab:annex1}.}
\label{fig:gap16}
\end{figure}

The observed transfer rate falls below this norm in every one of
the thirteen categories. Across the 8{,}405 records, the pooled observed
transfer rate is $65\,\%$ against a prescribed $100\,\%$: 2{,}958
records expected to be transferred, roughly one in three, are instead
recorded for
disposal.\footnote{One of the thirteen categories, the conclusion of
treaties, carries an exception
(Section~\ref{sec:framework}). It holds 216 of the 8{,}405 records, and
excluding it moves the pooled rate by less than a tenth of a point.}
Figure~\ref{fig:gap16} shows the position of each category, ordered
from the smallest to the largest shortfall.

The rates are counts over a near-complete enumeration
(Section~\ref{sec:completeness}), not estimates from a sample. What
differs across categories is only how many records a rate rests on,
from 158 to 2{,}169, and Figure~\ref{fig:gap16} gives that number
beside each row.

Belonging to a category is not the same as being governed by its
prescribed disposition: Annex Table~1 leaves the scope open, and a file
the agency judged to fall outside the description of the business is
not governed by it (Section~\ref{sec:framework}). That judgment is made
at registration (Section~\ref{sec:register}), and the Register does not
record it. The rate therefore measures the distance between
what the Guidelines prescribe for a category and what is recorded
against the files we place in it.

A second route runs through who has charge of the business. Where the
same business is handled by several offices, Annex Table~1 makes the
prescribed period apply to the agency responsible for the business, and
a note to Section~4 of the Guidelines permits a shorter period where another document
manager, in the same agency or in another ministry, has charge of the
same document.\footnote{Annex Table~1, note~iv; Guidelines, note~xiv to
Section~4.} The provisions allow a shorter period; that the
disposition follows is a matter of practice. Staffing requests are the
clearest case. The ministry's establishment division gathers the
requests of the whole organization, its regional bureaux included, and
puts them to the reviewing agencies, so transferring that division's
file suffices and the files held elsewhere are parts of it and may be
disposed of --- except where the establishment division is weak, or
where an unusual request obliges the division that made it to deal with
the reviewing agencies itself.\footnote{This division of labor is not
visible in the Register. It comes from an archivist with
experience of disposition review at the National Archives, asked in a
personal capacity.} The sixteen agencies have no regional
offices, so
this division of labor cannot be observed within the analytic sample;
it can be observed in the wider material collected. Among files whose
large-category names machinery or staffing, none of the 380 held by a
regional office is recorded for transfer, against $66\,\%$ of the
2{,}771 held at headquarters.\footnote{Large-category labels containing
\textit{kik\=o} (machinery) or \textit{teiin} (staffing), excluding
labels that name staffing only to exclude it; regional offices
identified by matching the manager field against the names of the
statutory classes of local branch office. Retrieval outside the sixteen
agencies is partial (Section~\ref{sec:completeness}), so these are
counts of what was collected rather than of the whole Register.} A
recorded disposal is therefore not always a
departure; some of it is a division of labor the Guidelines allow.

The shortfall runs one way, and it falls across the categories of
highest archival value rather than in a few isolated ones. Its size
varies with what the record concerns. The
categories closest to compliance are the central government's own
most authoritative decisions --- Cabinet Orders, within about two
percentage points of the prescribed rate, together with Cabinet
decisions, ministerial conferences, and ministerial ordinances,
all transferred at $85\,\%$ or above. The largest
shortfalls fall on the standards the government issues to parties
outside itself: standards for other administrative organs and
standards for local public entities are transferred least, at
$24\,\%$ and $38\,\%$. The ordering is not a clean one, and the
largest category is where it breaks: the enactment and repeal of
statutes, on 2{,}169 records, transfers at $54\,\%$: a
government's own most consequential business sits nearer the bottom
of the range than the top. Between the extremes the categories are
spread out rather than gathered into two groups.

\noindent The Register carries the disposition decided for each file
but no statement of why it was decided, so the reason for the gradient
cannot be read from it.
The categories at the top of the range document what the government
settled among its own organs, and the file that records how the matter
was settled exists only in the office that settled it. The standards
issued to other administrative organs and to local public entities
leave a copy with every
recipient. An officer may judge that the document is preserved
elsewhere: defensible as records management, wrong as appraisal, since
the recipient's copy documents receipt, and the process by which the
standard was set exists only in the issuing office's file.

How far the pattern can be read as deliberate depends on who makes
the judgment. The disposition is set by the office's document manager
--- ordinarily a division director, not an appraisal specialist --- at
registration, from that office's own schedule
(Section~\ref{sec:register}). The gradient is therefore a regularity
in routine administrative judgments made close to the business, not
the trace of any single decision. It does not follow that the officers
concerned took a view about archival value at all; a schedule
inherited from a predecessor, applied to like matters year on year,
would produce the same pattern.

Whether the differences between files follow
the category that marks a record's function or the agency holding it is
itself an analytic question, and Section~\ref{sec:var} takes it up.

\subsection{Disposition at the end of the retention period}\label{sec:gap-downstream}

This section is about timing: whether disposition takes place when
the schedule says it should. The Register supports the comparison
because it carries files at three points in their life: still within
their retention period, where the recorded disposition is a
forward-looking plan; past their scheduled expiry but held under an
extension; and past the end of their retention, where the entry is an
account of what the agency settled on.

Three dates in the Register bear on this. Each entry gives the
retention period, the date on which that period expires, and, where
the period has been extended, the original expiry date in the remarks
field. Because the period as published is the extended one
(Table~\ref{tab:schema}), we take the expiry date as the Register records it,
take the original expiry from the remarks where an extension is noted,
and group each file by the retention period originally set for it ---
the original expiry less the year of creation. The Register was
collected in the opening months of fiscal 2026, so a file whose
original expiry falls in fiscal 2025 or earlier has reached its
scheduled expiry. This part of the analysis uses the 97{,}024 files
with a determinate expiry; the indefinite forms of
Section~\ref{sec:register}, forms tied to an event, and forms expressed
as a term running from a date not fixed in advance, are excluded.

\begin{figure}[tbp]
\centering
\includegraphics[width=\textwidth]{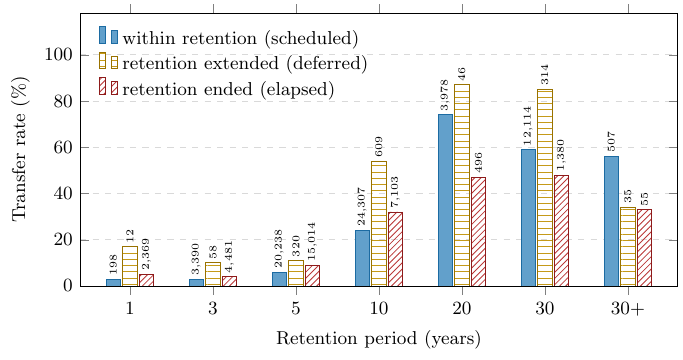}
\caption{Transfer rates by the retention period originally set, for
files still within that period (scheduled, blue), files past their
scheduled expiry whose retention has been extended (deferred, amber),
and files whose retention has run out (elapsed, red). The number above
each bar is how many files the rate is computed on.
$N=97{,}024$; the indefinite, event-based and ``after-specified-date''
retention forms excluded.
An entry in the elapsed group records the disposition the agency
settled on, not confirmation that it was carried out.}
\label{fig:expiry-states}
\end{figure}

The middle state has to be kept separate from the third. Reaching
scheduled expiry does not mean that a file has left the agency: where
an agency has extended the retention period, the file has been neither
transferred nor disposed of, and its disposition has been deferred
rather than settled. Figure~\ref{fig:expiry-states} reports the three
states separately.

Take the 20-year band, the retention length at which transfer is most
expected. Of its 4{,}520 files, 3{,}978 are still within retention and
carry a scheduled transfer rate of $74\,\%$. The remaining 542 have
reached their scheduled expiry: 46 are held under an extension and
transfer at $87\,\%$, and 496 have reached the end of their retention
and transfer at $47\,\%$. These are the figures to set beside the
government-wide rate of Section~\ref{sec:completeness}, since files
under extension are left out of the calculation until their extended
retention ends, which is the annual report's own convention.

The gap between the first and last of those rates cannot be read as
what happens at the end of retention, because the three states also
differ in when their files were created. Whether a file's retention has
ended is fixed by its year of creation --- at twenty years, in fiscal
2005 or earlier --- and Section~\ref{sec:reform} shows that the year of
creation matters a great deal.

Holding the retention period fixed and comparing files created on either
side of the year at which it ends removes that difference. At thirty
years, 500 files created between fiscal 1993 and 1995, whose retention
has ended, transfer at $50\,\%$, against 593 created between 1996 and
1998, still within retention, also at $50\,\%$. At twenty years the same
window holds 70 files and 60, too few to say anything. At ten years the
boundary falls at fiscal 2015, which is also the year at which the
transfer rate by year of creation steps down
(Section~\ref{sec:reform}), so the end of retention and that step
cannot be told apart there ---
Section~\ref{sec:reclassification} takes up what the coincidence is
likely to mean. What the
Register shows for files at the end of their retention is close to what
it shows for files created at about the same time and still within it
--- which is what one would expect if the disposition is settled at
registration and
seldom revisited (Section~\ref{sec:register}).

Deferral is visible but uncommon at this length: an extension is
recorded for 69 of the 542 files that reached scheduled expiry, and 46
of those extensions were still running when the Register was collected.
At ten years the corresponding counts are 1{,}054 of 7{,}712, with 609
still running. Across the whole sample 1{,}394 files are
under extension at the time of collection. Where extension does occur
it does not select the records that would have been disposed of: in
the 10-, 20- and 30-year bands, files under extension transfer at
higher rates than files still within retention.

At shorter retention lengths the direction reverses. In the 10-year
band the transfer rate among files whose retention has ended,
$32\,\%$, is higher than the scheduled rate among files still within
retention, $24\,\%$, and the 609 files under extension transfer at
$54\,\%$. Below the 10-year band transfer is rare in every state and
the rates are low in absolute terms.

A file that has reached the end of its retention carries an entry
describing the disposition the agency settled on; the entry is not a
confirmation that transfer or disposal was carried out. Execution is
recorded in the annual management-status report an agency renders under
Article~9(1), and file by file in the transfer and disposal ledger the
Guidelines require, which is not published. Nor should an entry that outlives
its expiry date be read as a file awaiting execution. The Guidelines
require each document manager to confirm the Register against holdings
at the end of the fiscal year, and once a file is transferred or
disposed of its details pass to the transfer and disposal ledger, so
the entry should come off. That the Register is a live list rather
than a cumulative one bears on Section~\ref{sec:reform} as well, where
it shapes what an earlier cohort of records can be taken to
be.\footnote{Guidelines, Section~6-2(1) and
note~i to Section~6, which requires the year-end confirmation, and
Section~6-2(3) for the passage to the ledger.} In practice this is not done
consistently, and entries persisting past expiry are
better read as a lag in the bookkeeping.

\section{The post-2011 decline in transfer and what it can be
attributed to}\label{sec:reform}

\subsection{The post-2011 transfer-rate decline and its decomposition}\label{sec:decline}

The Public Records and Archives Management Act came into force in
April 2011. Within the framework summarized in
Section~\ref{sec:framework}, transferring records of enduring value
to the National Archives is the principal mechanism through which
the Act's preservation aim is realized.

From April 2001 records management rested on
Article~37 of the Information Disclosure Act of 1999 and on
government-wide guidelines agreed between the ministries in February
2000~\citep{Guidelines2000}. Those guidelines already required the
Register, in substantially its present form and with the same
statutory threshold of one year, which is why pre-2011 files appear
in the data at all. They also fixed a three-level classification of
large, medium, and small categories. But the categories themselves
were for each agency to define according to its own business: there
was no government-wide list of categories of the kind Annex Table~1
now supplies. The one national table the 2000 guidelines carried set
minimum retention periods --- thirty, ten, five, three, and one year
--- by type of document, and said nothing about what should happen at
the end of them.

Disposition was allocated differently as well. At expiry an agency
chose among extension, transfer, and disposal, and transfer to the
National Archives rested on consultation between the Prime Minister
and the agency under Article~15 of the National Archives of Japan Act
of 1999, given effect by a Cabinet decision of March
2001~\citep{Cabinet2001}. The 2000 guidelines themselves noted that
criteria for transfer ought to be settled by such consultation, which
is a fair indication that no category-level rule existed. The
prescribed disposition attached to a category, which
Section~\ref{sec:gap-prescribed} measures against, is thus an
innovation of the 2011 framework, and no comparable measurement can
be made for the earlier period. What can be compared across the
boundary is the observed transfer rate, and that is what this section
does.

The Act followed a
Cabinet advisory conference which reported in November 2008, after
twelve sittings that included a survey of practice in every
agency~\citep{Yushikisha2008}. The conference named three obstacles
to transfer: nothing was
transferred unless the agency and the Cabinet Office agreed, so the
view of the holding division prevailed and the professional opinion
of the National Archives was not, in the report's words, respected;
the decision was taken only after the retention period had ended, by
which time the officer who created the file and knew its contents
best was no longer party to it; and agencies extended retention
periods beyond what business required, with the result that transfer
did not proceed.

The Act answers each of these. The disposition is now fixed as early
as practicable in the file's life, and in practice at registration,
rather than after its retention has ended, so that it is settled
while the creating office still holds the matter. The
National Archives gives specialist advice at that point, and the
Guidelines require the agency to act on it. And Article~8(2) reverses
the default: an agency may no longer dispose of a file at expiry
without the Prime Minister's consent, where formerly it could not
transfer one without the Cabinet Office's agreement. Fixing the
disposition at registration bears on extension as well: an agency that
has already settled what will become of a file has less reason to
extend its retention in order to put the decision off. The mechanism
intended to strengthen preservation was therefore procedural --- a
change in who must agree to what, and when.

Extension, the third of these, is the one this paper can observe
directly, and
fifteen years after the Act it persists on a smaller scale than the
2008 report describes. Extension is recorded for 69 of the 542 files
that reach scheduled expiry in the 20-year band and for 1{,}054 of
7{,}712 in the 10-year band (Section~\ref{sec:gap-downstream}), so it
is no longer the ordinary way a retention period ends. The Act did not
remove the gap between the disposition the Guidelines prescribe for a
category and the one the agency enters, which
Section~\ref{sec:gap-prescribed} measures at the schedule stage.

The transfer rate before and after the reform differs markedly.
Among the sixteen agencies, records created in 2010 or
earlier were transferred at a rate of $46\,\%$; records created in
2011 or later, at $20\,\%$. The transfer rate fell by some
twenty-seven percentage points across the legislative boundary and
has remained at the lower level since. A reform whose stated aim
was to strengthen the preservation of historical records was thus
followed by a fall in the rate at which records reach the
archives. Section~\ref{sec:reclassification} asks how much of that
fall is a change in practice and how much a property of the Register
itself.

\begin{figure}[tbp]
\centering
\includegraphics[width=\textwidth]{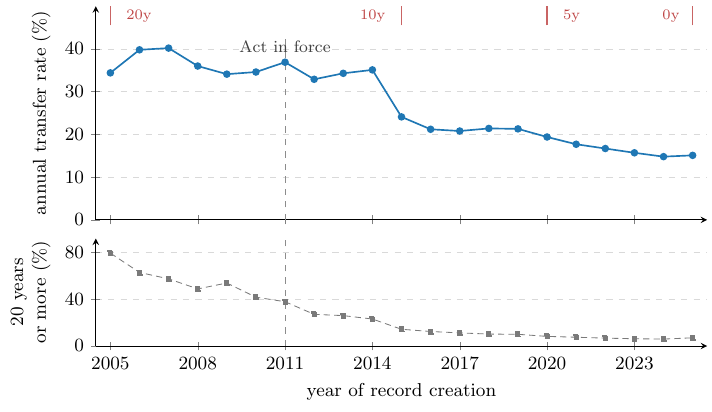}
\caption{Upper panel: the annual transfer rate by year of record
creation, across the selected agencies. Lower panel: the share of the
same records scheduled for twenty years or more, the retention lengths
at which transfer is usual. The dashed line marks April 2011, when the
Act entered into force; the rate does not break there but between 2014
and 2015. The marks at the top are the expiry horizons, set out from
the right: 2025, where a file has no retention left to run, and the
years of creation at which files of five, ten and twenty years had
reached the end of their retention by fiscal 2025, and
so had become eligible to leave the Register
(Section~\ref{sec:reclassification}).}
\label{fig:lawyearly}
\end{figure}

The aggregate comparison hides when the change occurred.
Figure~\ref{fig:lawyearly} shows the transfer rate by year of
record creation. The annual series sits below the
pooled pre-reform rate of $46\,\%$, because that pooled rate also
includes older long-retention records, created before the series
begins in 2005, that transfer at higher rates. The rate did not fall
when the Act took effect:
it held near the pre-reform level through 2014, dropped sharply
between 2014 and 2015 (from $35\,\%$ to $24\,\%$), and has declined
gradually since. The break falls four years after the legislative
date, an interval that invites reading it as a reclassification
working through with a lag. Section~\ref{sec:reclassification} says
why it will not bear that reading.

The lower panel of the figure is what moves with it. The share of
records scheduled for twenty years or more, which are the records most
often transferred, falls from $80\,\%$ in 2005 to $23\,\%$ in 2014 and
$6\,\%$ by 2024.\footnote{A period stated in years, of twenty or more.
The forms that run until a matter concludes, and the perpetual form
used for documents in continuing use, are not periods in years and are
not counted.} The composition had
therefore been moving against transfer since well before the Act, and
had gone on moving for four years after it, without the recorded rate
following until 2015.

A decline of this size can arise from several sources with
different archival implications, and they can be separated by
asking where the records sit. We group records by the combination of
holding agency and large-category --- ``the Patent Office's
budget-related records'' is one such combination, ``the Digital
Agency's personnel records'' another --- and each combination has its
own transfer rate. The overall rate is the average of these, weighted
by how many records each holds. It can therefore fall for four
different reasons:

\begin{itemize}[nosep,leftmargin=*]
\item \emph{Within}: a combination present on both sides of the 2011
  boundary transfers a smaller share of its records than before. This
  is a change in how an agency treats records of that function --- a
  behavioral change.
\item \emph{Between}: the combinations themselves keep their rates,
  but records shift toward combinations that transfer less. This is a
  change in how records are classified, not in how they are judged.
\item \emph{Exit}: combinations that existed before 2011 and not
  after.
\item \emph{Entry}: combinations that appear only after 2011.
\end{itemize}

\begin{figure}[tbp]
\centering
\includegraphics[width=\textwidth]{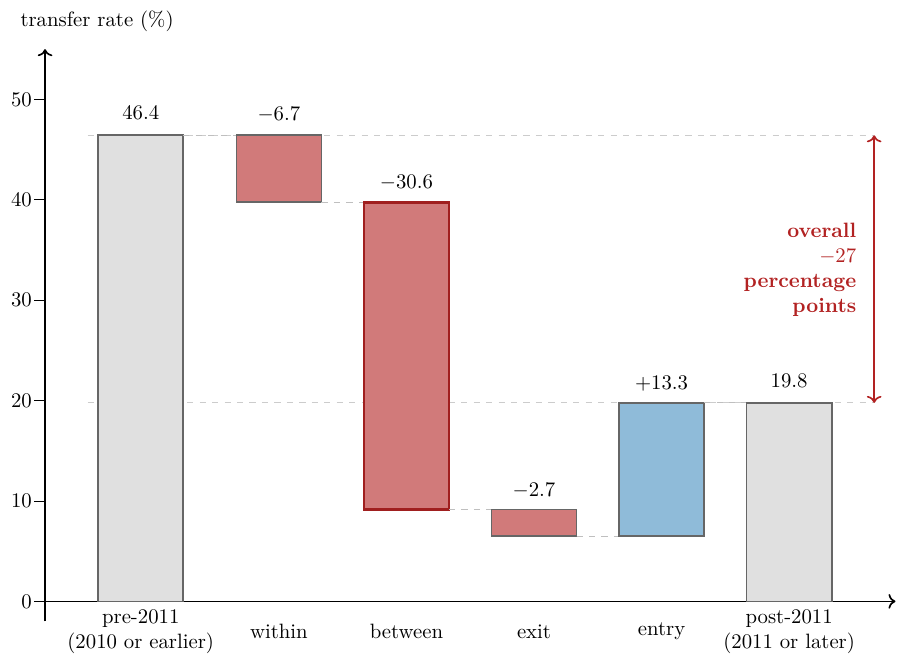}
\caption{Shift-share decomposition of the 2011 transfer-rate change
(combination: agency $\times$ large-category). Endpoint gray bars
show the observed rates before and after the reform; the four
intermediate bars show each component's contribution (red
suppresses transfer, blue raises it). The combinations do not
condition on the retention period, so a change in the mix of
retention periods enters the between component
(Section~\ref{sec:decline}).}
\label{fig:shiftshare}
\end{figure}

\noindent Shift-share decomposition assigns the overall change to
these four sources. The pre-reform mean transfer rate was $46\,\%$
(over 13{,}195 records created in 2010 or earlier) and the post-reform
mean $20\,\%$ (over 98{,}013 records created in 2011 or later;
one record lacks a year of creation and is excluded from the
by-year comparison), a net change of approximately
$-27$ percentage points. Of this, the within
component contributes $-6.7$ points, the between component $-30.6$,
exit $-2.7$, and entry $+13.3$ (positive, because the combinations
that appear after 2011 transfer at higher rates than the average of
those that disappear, partially offsetting the decline);
Figure~\ref{fig:shiftshare}.

The between component dominates. In magnitude it accounts for more
than the entire observed decline; the entry component works the other
way and offsets part of it, while within and exit add to it on a
smaller scale. How agencies treat records
of a given function under a given combination --- the within
component --- changed only modestly. The substantive change was
in the mix of combinations in which records are registered: a larger
share of post-reform records sits in combinations that transfer little,
and a smaller share in those that transfer much.

The turnover of combinations across the boundary is itself
substantial. Of the combinations observed in either period, 189
were common to both, 1{,}848 appeared only after 2011, and 37 only
before. The post-reform system operates on largely different
combinations from the pre-reform one, although with 13{,}195 records
before the boundary against 98{,}013 after, some of that turnover is
what the difference in numbers alone would produce.

One dimension the combinations do not hold fixed is the retention
period, and it carries most of the change. Grouping the same records
by the retention period the Register publishes, rather than by agency
and category, puts $-17.5$ of the $-26.7$ points in the mix of
retention periods and $-9.2$ in the rates within them. Thirty-year
files are $56\,\%$ of the pre-reform records and $7\,\%$ of the
post-reform ones; five- and ten-year files together are $26\,\%$ and
$73\,\%$. We find the same movement inside the 189 combinations of
agency and large-category that carry records on both sides of the
boundary, so it is not an effect of new categories appearing.

How that shift can be read turns on the property of the Register set
out in Section~\ref{sec:gap-downstream}: entries leave it as files are
transferred or disposed of. A five-year file created in 2008
reached the end of its retention in fiscal 2013 and a ten-year file in
fiscal 2018, while a thirty-year file created in the same year will
not until fiscal 2038. Of the records created in 2010 or earlier,
$41.7\,\%$ have passed the end of their retention period against
$30.2\,\%$ of those created later, and within the earlier group that
proportion runs from every one of the five- and ten-year files down to
$15.0\,\%$ of the thirty-year ones.

\subsection{What the Register shows about the
decline}\label{sec:reclassification}

Whatever produced the decline, it was not a change in how agencies
treat a given kind of record. The disposition attached to a particular
category in a particular office moved very little across the boundary;
what moved was the composition of what stands registered. That holds
on every grouping of the records we have tried.\footnote{The within
component is $-6.7$ points on agency and category and $-9.2$ on the
retention period, against a total of $-26.7$. On the holding agency
alone it is $-29.2$, so it is conditioning on what the record is
about, rather than grouping as such, that removes it.} For an archival
reading this is the first thing to fix: no cohort of officers began
appraising the same work differently in 2011.

The year at which the series breaks will not carry that reading
either. It does not
run continuously across the 2010--2011 boundary,\footnote{A Chow test
at the 2010--2011 split gives $\chi^2_2 = 308$, $p < 0.001$. The test
asks whether one regression line fits the years on both sides of a
given date, or whether two separate lines fit better.} and searching
it for the years at which the level shifts most sharply, without
telling the procedure where to look, never returns 2011: the years
returned are 2005 and 2015, and across the wider sweep 1995, 2000 and
2020 as well. Four of those five ---
$2025-20$, $2025-10$, $2025-30$ and $2025-5$ --- are the years of
creation at which files of a standard retention length reached the end
of their retention in fiscal 2025, the last year completed before the
Register was collected. The search finds the horizons at
which the Register empties, not dates at which agencies changed what
they do.

The Register supports the description and not the cause. A
reform that shortened retention across much of government business
would produce the change of composition just described; so would a
register that sheds files as their retention ends, since the earlier
cohorts would then be what remains of those years rather than what
they contained, weighted toward the long periods that transfer most.
The two are not exclusive, and the Register carries no field that
separates them. Section~\ref{sec:conclusion} sets out what would.

This bears on how the gap of Section~\ref{sec:gap} should be read.
That gap is measured on currently registered files rather than across
the 2011 boundary, so it does not rest on the pre- and post-reform
comparison. The same point applies to it nonetheless: part of the
observed shortfall will be a by-product of how records are classified
rather than of disposal decisions taken record by record.

None of this is a claim that individual files are misfiled. The
Register gives no basis for judging whether a particular file was
placed in the right agency category, and we make no such
judgment.\footnote{The decomposition uses the agencies' own
large-categories exactly as the Register records them.} What can change without any file being
misfiled is the architecture: which categories exist, and what
disposition each carries. The gap of Section~\ref{sec:gap} opens
between the national standard of the Annex Tables and what an agency's
own categories direct, so it can widen while every file sits in the
category that fits it. It is enough that a category now leads to
disposal where the category it replaced led to transfer --- which is
to say that the place to look for the shortfall is the schedule, not
the officer.

\section{Record function and the holding agency as sources of
disposition variation}\label{sec:function}

A prior structural question remains: does a file's disposition follow
the organization that holds it, the kind of work it records, or the
medium it is kept in?

\subsection{Function and organization}\label{sec:var}

Suppose we know one thing about a
file and nothing else --- its parent ministry, or its agency, or its
large-category. Which of the three brings us closest to knowing
whether it was transferred or disposed of? The calculation divides the
differences among files between the three groupings, and reports how
much of the difference none of them accounts for.\footnote{The method is a
weighted variance decomposition of the binary disposition outcome
across the nested levels, with $95\,\%$ percentile bootstrap
intervals from 200 resamples. We also fit a Bayesian multilevel model,
whose partial pooling shrinks the means of small categories toward the
average, and it reaches the same conclusion under three prior settings. A variance share, unlike the
rates in Section~\ref{sec:gap-prescribed}, is estimated rather than
counted, and the interval reports how far the estimate moves under
resampling.} The large-category
(Section~\ref{sec:register}) is the agency's own filing
category (for example, ``personnel'', ``budget'', or ``national
assembly liaison''), distinct from the standardized categories of
Annex Table~1 used in Section~\ref{sec:gap}. Although its wording is
agency-specific, it follows functional lines: similar functions recur
under similar names across agencies, making the large-category a
record-level marker of function.

\begin{figure}[tbp]
\centering
\includegraphics[width=\textwidth]{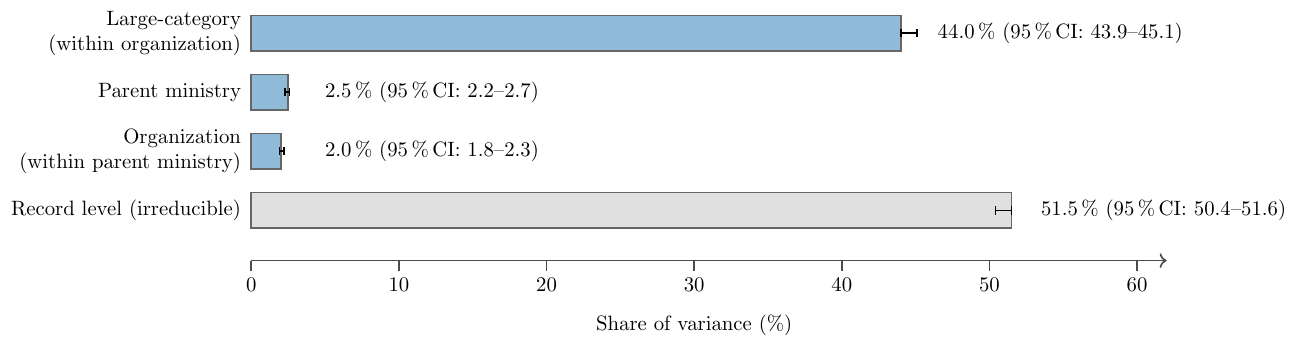}
\caption{Four-level variance decomposition of the disposition
outcome (analytic sample, $N=111{,}209$). Bars show the share
of total variance at each grouping level (blue, modeled levels;
gray, the irreducible record-level term). Marks show $95\,\%$
percentile bootstrap intervals ($200$ resamples).}
\label{fig:vardecomp}
\end{figure}

About half of the difference between files --- $51.5\,\%$ --- is not
accounted for by any of the three groupings: two files in the same
category of the same agency can still be disposed of differently. That
share cannot be driven to zero, since each disposition is a single
yes-or-no decision and no grouping predicts such decisions exactly.
Of the half that grouping does account for, almost all belongs to
the large-category, which accounts for $44.0\,\%$ of the total. The
holding agency and the parent ministry together account for
$4.5\,\%$.\footnote{In the analytic sample several parent ministries
(e.g., MEXT, MHLW) contribute only a single selected agency, so the
within-parent organization variance is identified on a thin design;
both organizational-level shares are small in absolute terms.}
Figure~\ref{fig:vardecomp} shows the four levels with their
intervals.

The gap of Section~\ref{sec:gap} and its category-by-category
structure are associated with the record's function, not with the
agency holding it: the across-category gradient --- records of
internal government conduct transferred, records directed at outside
parties disposed --- is associated with the function rather than with
the institution. The large-category is therefore the more informative
of the two predictors of disposition, a property used in
Section~\ref{sec:ai}.

The decomposition does not establish two things.
The categories are nested inside the agencies: the sample carries
1{,}862 distinct large-category labels, most of them peculiar to a
single agency, so the two terms cannot be separated cleanly and the
small agency share is in part a property of that nesting. Nor does a
small agency share mean that agencies treat the same function alike.
Comparing agencies that share a large-category label directly, we find
transfer rates that converge for some functions and diverge widely for
others;\footnote{Setting aside numbering prefixes, five large-category
labels appear, with at least thirty records each, in five or more of
the sixteen agencies. Transfer rates across the agencies sharing a
label run from $0$--$7.8\,\%$ for personnel (nine agencies) and
$0$--$25.9\,\%$ for document management (nine) to $1.7$--$30.2\,\%$
for public relations (eight), $0$--$63.8\,\%$ for contracts (five),
and $9.7$--$73.6\,\%$ for the Diet (six).} the claim supported here is
about which grouping predicts the
disposition, not about agreement between agencies.

\subsection{The recording medium}\label{sec:media}

A paper record and an electronic one may not fare alike. It is a
common expectation that paper is the more likely to be disposed of,
whether because it survives less well or because it is handled less
carefully, and the expectation is worth testing on the records the
Guidelines expect to be transferred
(Section~\ref{sec:gap-prescribed}), where a disposal is a departure
whatever the medium.

Counted across the sixteen agencies together, paper does fare worse.
Among records expected to be transferred, disposal is about twice as
common for paper as for electronic, and holding the year of creation
constant makes the difference wider rather than
narrower.\footnote{Odds ratios of $1.84$ crude and $2.47$ pooled
across creation-year strata, $95\,\%$ CI $[2.19, 2.80]$. An odds ratio
of $2$ means the odds of disposal are twice as high for paper; $1$
means no difference.}

The difference does not survive being asked of one agency at a time.
Set a paper record beside an electronic one held by the \emph{same}
agency, created in the same year, scheduled for the same period and
filed in the same standardized category, and the two are disposed of
at the same rate.\footnote{Odds ratio $1.11$, $p=0.28$, from a model
with agency, year, retention band and category held fixed; and $1.03$
for the average agency in a model that lets the medium matter
differently in different agencies, with an interval spanning both
directions.}

\begin{figure}[tbp]
\centering
\includegraphics[width=0.85\textwidth]{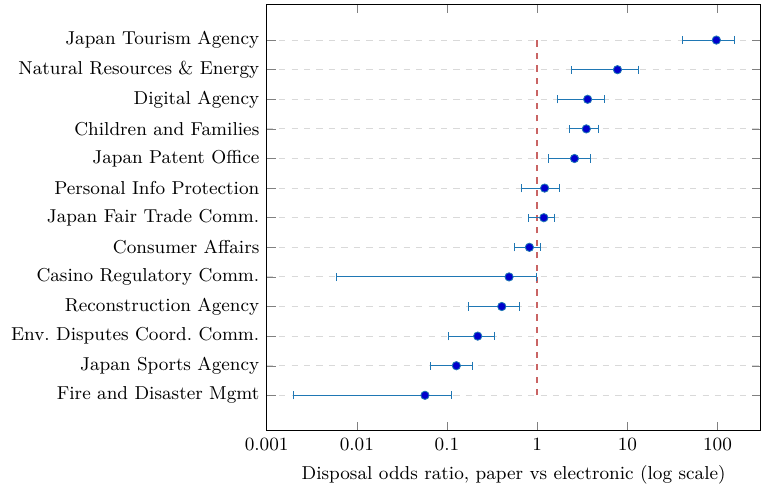}
\caption{How much likelier a paper record is to be disposed of than an
electronic one, agency by agency, among the records the Guidelines
expect to be transferred. The dashed line marks no difference; to its
right paper fares worse, to its left better. Bars give the range the
estimate is consistent with. Three agencies are omitted for holding
fewer than thirty records in both media.}
\label{fig:media-forest}
\end{figure}

The finding is what the average conceals: the agencies disagree with one another, and
strongly. In some of them a paper record is at least as likely to be
transferred as an electronic one; in others the odds of disposal for
paper run to several times those for electronic, and in one to a
hundred times (Figure~\ref{fig:media-forest}). The medium matters, but
what it does depends on whose hands the record is in, and the two
directions cancel when the agencies are counted together.\footnote{The
spread across agencies is large in the same model: a standard
deviation of $2.1$ on the log-odds scale, against an average near
zero.}

The pattern of Section~\ref{sec:var} extends to this attribute: the
paper--electronic gap is organizational rather than physical. Whether
a paper record is at greater risk of being disposed of against the
norm depends on which agency holds it, not on the medium.

The Register cannot show what distinguishes the agencies. Three
differences are plausible and none observable here: how far an agency's
business has moved onto systems designed to hold records, so that the
electronic copy is the working document in some and the paper in
others; whether it has settled, in policy or in habit, which copy is
the record when the same content exists in both media, a question the
Guidelines require to be faced but leave to the agency; and how far its
staff treat electronic material as durable, which is as much a matter
of culture as of technology --- an agency whose business has been
digital since it was founded and one whose officers work with paper in
the field are unlikely to hold the same view.

\section{Machine detection of disposition outcomes and norm
violations}\label{sec:ai}

If the pattern described in
Sections~\ref{sec:gap} and~\ref{sec:var} is regular enough to be
detected automatically, a classifier given the attributes a record
carries in the Register should recover its disposition and identify
records whose recorded disposition departs from the norm. The aim is not to make a case for
automating appraisal but to measure how far the regularity
extends and where it stops.

\subsection{Predicting the recorded disposition}\label{sec:ai-predict}

We train the classifier described in Section~\ref{sec:approach}
(LightGBM, \citealp{Ke2017}) to predict, for each file in the analytic
sample, whether its recorded disposition is transfer or disposal.
It uses the Register attributes listed there, without tuning; the
figures below are a
conservative floor for what a task-specific system could achieve. The model is trained on 82{,}535 records --- those created in
2022 or earlier, together with the one record whose year of creation
cannot be read --- and tested on the 28{,}674 records created in
2023 or later (Section~\ref{sec:approach}).

Across the test records, the model predicts the recorded
disposition correctly in $94.6\,\%$ of cases. Most of these records
carry a recorded disposition of disposal ($84.8\,\%$), reflecting the
predominance of short-retention records among those created in 2023 or
later, so a rule that simply answered
``disposal'' every time would already be right $84.8\,\%$ of the time.
The model improves on that by about ten percentage
points.\footnote{Area under the ROC curve: $0.97$ here, and $0.94$ on
the violation task of Section~\ref{sec:ai-zones}. The measure runs
from $0.5$ (chance) to $1.0$ (perfect separation).}

What decides a file's fate is what the file is about. The category
the agency itself assigned carries the prediction; the record's title,
its retention period, its medium (Section~\ref{sec:media}) and the
agency holding it add next to nothing, and two of them nothing at
all.\footnote{Macro-$F_1$ with each feature group removed in turn and
the model retrained: $0.8538$ at baseline, $0.8395$ without the large-
and medium-category labels ($-0.0143$), and between $-0.0013$ and
$+0.0016$ for every other group. We repeated the ablation under random
cross-validation, and it agrees.} A model given the whole of the Register ends up reading the
line an archivist would read first. This mirrors the
variance result of Section~\ref{sec:var}: function carries the
predictive signal; organization does not.

\subsection{Detecting norm violations and the zone of
machine agreement}\label{sec:ai-zones}

Predicting the recorded disposition is a regularity check. The
archivally consequential task is the one defined in
Section~\ref{sec:gap}: among the records the Guidelines expect to be
transferred, identifying those instead disposed of --- the norm
violations. We train the same model on this narrower task. Of the
$8{,}405$ records mapped to a full-transfer category, $6{,}391$
were created in 2022 or earlier (used for training) and $2{,}014$
were created in 2023 or later (held out for testing); the held-out
set includes $722$ records ($35.8\,\%$) that were disposed of
against the norm.

Applied to the held-out records, the model identifies norm
violations correctly in $87.4\,\%$ of cases, against the
$64.2\,\%$ a rule answering ``no violation'' every time would
reach. The two errors are not symmetric: of the records the
model flags as violations $94\,\%$ are violations, but it flags
only $69\,\%$ of the violations present.\footnote{Precision and
recall on the held-out set.} That is why the use
proposed below sets the model's prediction beside the recorded
disposition rather than in place of it.
Table~\ref{tab:ml} summarizes the two tasks side by side.

\begin{table}[tbp]
\centering
\caption{Classifier accuracy on the two tasks. Accuracy is the
share of held-out records on which the model's prediction matches
the recorded outcome.}
\label{tab:ml}
\small
\setlength{\tabcolsep}{8pt}
\renewcommand{\arraystretch}{1.2}
\begin{tabular}{lrrc}
\toprule
\textbf{Task}                          & \textbf{Training} & \textbf{Held out} & \textbf{Accuracy} \\
\midrule
Predicting recorded disposition        & $82{,}535$        & $28{,}674$        & $94.6\,\%$        \\
(transfer vs.\ disposal)               &                   &                   &                   \\
\addlinespace
Identifying norm violations            & $6{,}391$         & $2{,}014$         & $87.4\,\%$        \\
(disposal in full-transfer category)   &                   &                   &                   \\
\bottomrule
\end{tabular}
\end{table}

\begin{figure}[tbp]
\centering
\includegraphics[width=0.92\textwidth]{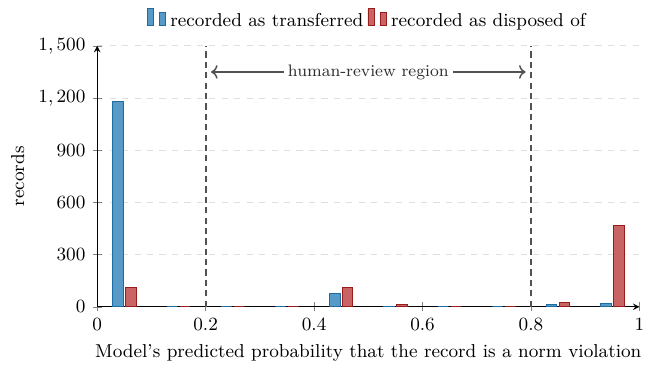}
\caption{Held-out records by the model's predicted
probability of norm violation, in bins of $0.1$. Bars show the
recorded outcome (transferred, blue; disposed of, red). Dashed
lines mark the human-review region between $0.20$ and $0.80$.}
\label{fig:zone}
\end{figure}

The aggregate accuracy is less informative for the archival
question than the structure of the model's confidence. Sorting
the held-out records by predicted probability of violation,
$1{,}809$ records ($89.8\,\%$) carry a probability below $0.20$
or above $0.80$ (Figure~\ref{fig:zone}).\footnote{The thresholds are
not tuned: the predicted probabilities cluster at the extremes and the
ranges $[0.10,0.40)$ and $[0.60,0.80)$ are nearly empty, so any
threshold pair inside them gives the same assignment.} In this
confident region, the recorded disposition matches what the
disposition pattern would predict in $92\,\%$ of cases. The
remaining $205$ records
($10.2\,\%$) fall in the intermediate range, where the pattern is
ambiguous; here the recorded outcome matches the model's
prediction only $44\,\%$ of the time --- no better than guessing.
These records require human judgment.

The $8\,\%$ of confident-region records whose disposition does
not match the pattern are the model's errors and departures from
the pattern at once; it is the second description that makes them
worth looking at. Some are the schedule-recorded
violations of Section~\ref{sec:gap}: records expected to be
transferred but in fact disposed of. Others reflect case-specific
judgment based on factors not captured in the registered
attributes. The Register records the decision but not the
reasoning, so these data cannot distinguish the two.

The records that warrant individual
review are an identifiable minority: those in the intermediate
zone, where the model is uncertain, and those in the confident
zone whose disposition departs from the dominant pattern. The
result is not that appraisal can be automated, but that records of
this kind --- currently invisible without record-by-record
inspection --- can be identified at scale from data the agencies
already publish.

\section{Discussion}\label{sec:discussion}

\subsection{Disposition under delegation and under macro-appraisal}

The empirical pattern shown in Section~\ref{sec:var} ---
disposition heterogeneity governed by record function rather than
by the holding agency --- resembles the outcome a macro-appraisal
regime is designed to produce.
Cook's \citeyearpar{Cook1992} argument was that records sharing a
societal function, though created by different agencies, should be
appraised as a whole rather than agency by agency, so that the
retention and disposal decisions set for one function carry an
overarching consistency across every agency that creates records of
it. Where schedules are designed on those lines, the observed
disposition of records would be expected to organize primarily around
function.

The pattern emerges from a regime that is not itself macro-appraisal
based, though something akin to macro-appraisal is provided for in a
limited way: the policy-matter clause of Annex Table~2, described in
Section~\ref{sec:framework}, which transfers records of particularly
important policy matters even where the category table marks them for
disposal. The clause is not dormant: the Cabinet Office directed in 2020
that records of the response to COVID-19 fell within it, across
government and irrespective of the category a file sits in
\citep{CabinetOffice2020covid}, and the selections agencies make under
the requirement that accompanies it are published year by year
(Section~\ref{sec:framework}). What is not available is any measure of
how far it reaches in records. The Register records the disposition set
on a file but not the criterion that produced it, and the annual reports
give transfer totals without a breakdown, so the clause cannot be
counted from the published record. Otherwise the Japanese
system operates as agency-level
delegation.

Delegation and macro-appraisal are not the same axis. The first
concerns where authority lies and the second how archival value is
determined, so what follows from delegation is a tendency rather than
a definition. Where each agency's schedule is written without regard
to how the same function is performed elsewhere in government, the
perspective informing it is that of the single agency, and that is
micro-appraisal whatever the authority structure is called. A
delegated regime under strong central direction could in principle be
macro-appraisal in substance. This one gives no such direction.
The National Archives reviews the disposition set on each
file, at registration --- except at the shortest retention periods
(Section~\ref{sec:framework}) --- and again before disposal, but it
reviews files
rather than schedules, and it neither leads nor oversees appraisal
across government. The Layer-3 Schedules an officer actually applies
are not quality assured by any body outside the agency, though the
Layer-2 Rules require the Prime Minister's consent with the Public
Records and Archives Management Commission consulted first. One might
therefore
expect inconsistency between agencies in what is scheduled for
comparable functions. That was not the focus of this study and would
need the published schedules themselves; our own direct
check across agencies sharing a large-category label found
convergence in some functions and wide divergence in others
(Section~\ref{sec:var}), so the expectation is neither borne out nor
refuted. A different architecture, in which the
national archives leads schedule design across government on
macro-appraisal lines, is found in the macro-appraisal regimes of
Canada and Australia \citep{Cook2005,CunninghamOswald2005}.

The mechanism by which a delegation regime nonetheless produces a
function-dominant outcome is indirect, not designed: each agency
organizes its records into a hierarchy of large-categories whose
labels track operational function (``budget'', ``personnel'', and so
on) because that is the natural way to administer records day-to-day.
The Guidelines put the purpose of classification in those terms:
retrieving the document needed without delay, conducting official work
efficiently, ordering the officer's own thinking and the work itself,
and discharging the state's duty to account for its activities to
present and future citizens.\footnote{Guidelines, note~i to
Section~4.}
These agency-specific large-categories therefore serve as a
record-level marker of function across government, which is not what
they were designed for: where the Guidelines direct classification with
reference to Annex Table~1 the reference is made agency by agency
(Section~\ref{sec:register}), and outside the businesses that table
covers the labels answer to the agency's own work alone.
When schedules are applied at the level of large-categories,
function-based disposition follows from function-based filing, not from
function-based schedule design.

This decoupling is what the study adds to the theoretical discussion.
Where macro-appraisal is not deployed, the theory has no expectation
about how disposition will be organized, and the function-organized
pattern found here shows that such a pattern can arise under delegated,
non-macro-appraisal schedule design. Disposition outcomes can therefore
carry a macro-appraisal-shaped structure under either architecture;
which regime produces
\emph{better} outcomes --- in defensibility,
implementation consistency, or archival yield --- must be
addressed empirically, not by architectural argument.

\subsection{Patchy implementation as a recurring pattern}\label{sec:patchy}

That implementation is uneven across a government is not peculiar to
Japan. It is what the monitoring arrangements described in
Section~\ref{sec:intro} exist to detect, whether by requiring agencies
to report on their own compliance or by auditing them
\citep{NARA2024,ANAO2025}. Where macro-appraisal has been deployed,
the accounts of how it was put into effect describe the same thing
from the other side: a strategy that proceeds by ranking functions and
working through them in order \citep{CunninghamOswald2005}, over a
period measured in decades \citep{Cook2005}. None of these gives
a measure at the level of the individual record against the
disposition prescribed for it.

The patterns reported in this paper are consistent with this
international picture. The twenty-seven-percentage-point decline across
the 2011 boundary is one such case.
Section~\ref{sec:reform} traces it to a change in the composition of
what stands registered rather than to a change in how any kind of
record is treated, so what is measured moved without a corresponding
change in what the rules require. The disposition-prediction model
points the same way. Scored agency by agency, its accuracy runs from
about $83\,\%$ to about $97\,\%$ across the sixteen, and that
spread sits not in what the regulatory
regime requires but in how routinized disposition practice has
become within each agency. The recording-medium analysis of
Section~\ref{sec:media} shows the same unevenness, the apparent
paper--electronic gap proving to be a property of agency practice
rather than of the medium itself.

What the Japanese case adds is resolution: with a
published Register at the level of administrative document files, the
unevenness can be measured rather than inferred.

\subsection{Defensibility, rigor, transparency, and the role of AI}\label{sec:dft}

We take three criteria for judging a disposition process:
defensibility (can decisions be justified against the governing
policy intent?), rigor (does the decision process withstand
scrutiny on its own terms?), and transparency (are process and
outcomes visible to outside review?). All three bear on the
findings of this paper.

The Japanese regime is comparatively strong on transparency at the
schedule level, because of the public Register that this study
analyzes. Each administrative document file is visible to outside
scrutiny, with its scheduled disposition. The findings of
Section~\ref{sec:gap}, in which schedule-recorded violations of the
prescribed disposition can be observed directly, are themselves a
product of this transparency.

Defensibility and rigor, by contrast, are tested by the same
findings. A category in which one in three records is scheduled
for disposal against a prescribed disposition of full transfer
raises a defensibility question: how is the disposal of these
records to be justified within the policy framework? 
The answer is not necessarily that the regime has failed. The gap may reflect
mechanisms the present data cannot separate: classification choices made under
operational constraint, judgments of the kind described in
Section~\ref{sec:gap-prescribed}, or divergence between an agency's own
schedule and the national standard. That divergence matters most for
appraisal. Because the recorded disposition is entered at registration from
the holding office's own schedule, a shortfall against Annex Table~2 is
transmitted by that schedule rather than corrected at the point of
disposition, and the remedy would lie in schedule design. That is also where
the process is least examined, which is the question rigor asks: the
disposition is set by a division director rather than an appraisal
specialist, and the schedule he works from is not itself reviewed.

That leaves the question of why the National Archives, which reviews
disposition at both stages and may require that a file not be disposed
of, does not object more often. The unit of review is part of the
answer: it takes the file against the schedule its holding office is
working to, so a file whose recorded disposition matches that schedule
is not a divergence at the point of review, however far the schedule
stands from Annex Table~2; and at three years or less there is no
review at registration at all. Scale is the other part: of the
4.02 million files re-reviewed before disposal in fiscal 2024, about
4{,}700 drew a transfer instruction
(Section~\ref{sec:framework}). Whether the rest passed unremarked or
were accepted on their merits cannot be settled here, since the reviews
are not published file by file. The difference matters. If they were
accepted on their merits, the shortfall lies in the schedules rather
than in the files, and the National Archives does not review the
schedules.
Either way, the gap
can now be measured, where previously it could
only be raised in general terms.

The detection result of Section~\ref{sec:ai} bears directly on these
criteria. A classifier that reproduces the disposition pattern
closely, using features routinely available in the
Register, makes the defensibility question operational. It scores the
recorded disposition against the standardized category, which is the
comparison the file-by-file review does not make. Records
the model identifies as likely violations but whose recorded
disposition indicates transfer can be reviewed for confirmation;
records the model identifies as likely transfers but whose recorded
disposition indicates disposal can be reviewed as candidate norm
violations. With most records falling in zones where the model
can be applied at scale and a small remainder routed to human
review, this kind of AI use augments transparency by making
schedule-recorded violations easier to identify, while preserving
human judgment for cases where the model itself is uncertain.

Whether AI can also support the disposition decision itself, beyond
verification, is a separate question, and the institutional part of it
comes first: who answers for a disposition arrived at with a model's
help, and to whom. A tuned model and a clearer specification of what
it contributes are the lesser requirement. The claim this paper makes is narrower: the
function-level disposition pattern observable in the Register is
sufficiently regular that machine learning can single out the records
that depart from it, and this can inform
the long-standing concerns of defensibility, rigor, and
transparency in records disposition.

\FloatBarrier
\section{Conclusion}\label{sec:conclusion}

Two of the findings bear on archival theory in ways
Section~\ref{sec:discussion} takes up: that a function-dominant
disposition structure arises in a regime conducting no cross-agency
functional appraisal, and that disposition norms recorded at scale are
regular enough to support computational analysis. A further point,
which emerged in the course of establishing the second finding rather
than as a finding of its own, bears on method: what a published
register of current holdings will support is narrower than it looks,
because the register is continually emptied of what has been disposed
of, and a comparison across years is therefore a comparison of what
survives.

This paper has presented four findings about records disposition
in a delegation-model regulatory regime, on the basis of
approximately 111{,}000 administrative document files across
sixteen agencies. The four findings, set out
in Sections~\ref{sec:gap}--\ref{sec:ai}, are: a systematic shortfall of
observed transfer rates against those prescribed; a
twenty-seven-percentage-point decline in recorded transfer rates across
the 2011 reform, which is a change in the kinds of record the Register
holds rather than in how any one kind is treated; a
disposition pattern governed primarily by
record function, the agency-specific large-category telling us far
more about a file's disposition than the agency and its parent
ministry combined; and a pattern regular enough that a classifier,
given attributes the Register already carries, narrows the records
warranting individual inspection to an identifiable minority.

Several limitations bear on the interpretation of these findings.
The principal analysis is restricted to sixteen agencies whose
Register can be retrieved near-completely; the largest cabinet
ministries, whose Register entries are not retrievable in bulk, are not
included. The nine standardized categories with a partial-transfer
designation are excluded from the gap calculations of
Section~\ref{sec:gap}. The Register records the scheduled and
recorded disposition of each file, not the deliberation that
produced the decision; the analysis is therefore one of
disposition outcomes, not of disposition reasoning. It records the
disposition decided for a file rather than its execution, so
Section~\ref{sec:gap-downstream} establishes what the Register shows at
the end of retention, not that a recorded disposition was in fact
carried out. Entries also vary in how closely they track the state of
the file. The 13{,}195 records created in 2010 or earlier
(Section~\ref{sec:decline}) belong, all but the last cohort, to the
arrangement the Act replaced, and there is no warrant for assuming
that the discipline of entry was then what it is now.

The shedding just described bounds what a comparison across the 2011
boundary can establish (Section~\ref{sec:reclassification}). Settling
whether the composition of
registered records changed because the reform rebuilt the category
systems would need the retired versions of the schedules, or the
agencies' own transfer and disposal ledgers, neither of which is
published; a cohort could otherwise be followed forward as it ages, but
that requires successive collections of the Register over years rather
than the single collection used here.

The Register is public, but the rule behind each entry is not. Only the
current version of a Layer-3 Schedule is published; the version in force
when a file was registered is not published, and the Register does not
record which line of which schedule was applied. Where a file in a
full-transfer category carries a recorded disposal, three readings
therefore cannot be separated: the schedule line itself departed from
Annex Table~2; the agency placed the file outside that category's
business, a question Annex Table~1 leaves open; or a line was wrongly
selected from a sound schedule. The schedules are themselves
administrative document files, and are themselves recorded for
disposal rather than transfer.\footnote{Among the sixteen agencies,
128 of the 132 entries whose title names a standard document retention
period schedule carry a recorded disposition of disposal; across the
whole Register the figures are 3{,}749 and 3{,}754.}

One of these limits sets the direction for what should follow: the
Register shows what agencies do, but not why. At several points
--- the gradient between records of internal decision and records
issued outward (Section~\ref{sec:gap-prescribed}), the reading of
entries that outlive their expiry date as a lag in the bookkeeping
rather than as files awaiting execution
(Section~\ref{sec:gap-downstream}), the spread
between agencies in
the effect of the recording medium (Section~\ref{sec:media}) --- we
have offered readings the Register can support but not establish.
Settling them requires interviews with the document managers who set
retention schedules and record dispositions, and with the officers
who classify files. Interviews would also have to distinguish the
possible sources of the function-dominant pattern reported in
Section~\ref{sec:var}: a central prescription that each office's
schedule transmits imperfectly, schedules copied from a predecessor
or from another agency, or officers taking a view of the function as
it is performed across government. The three carry different
implications for appraisal, and the Register cannot separate them.

Further research could also extend the present analysis to the
Layer-3 Schedules themselves, whose current versions are published and
whose earlier versions would have to be obtained --- separating the
three readings distinguished above requires both, and
reading them against the dispositions recorded under them would also
measure how much room they leave to judgment; to
incorporated administrative agencies and local public entities, whose
disposition is governed by the same Act but operates under
different institutional arrangements; to international comparison,
as comparable Register data become available; and to longitudinal
validation as new disposal cycles complete and the relationship
between schedule and implementation can be tracked over time.

\FloatBarrier

\section*{Declarations}
\backhead{Supplementary information} Supplementary information is provided with this
version and with the published article at \url{https://doi.org/10.1007/s10502-026-09561-w}.

\backhead{Acknowledgements} The authors thank Naoki Shimoju, Ryosuke Asai, Daisuke
Murakami, and Mikako Ogawa for their helpful comments and discussions.

\backhead{Author contributions} T.K. conceived the study, collected and curated the
data, performed the statistical and machine-learning analyses and the
category-mapping procedure, produced the figures and tables, wrote the account
of the Japanese regulatory framework, and wrote the original draft. A.C.
drafted the discussion of the findings in relation to macro-appraisal theory
and international practice. Both authors revised the manuscript.

\backhead{Funding} This work was funded in part by NX Wanbishi Archives Co., Ltd.

\backhead{Data availability} The primary data analyzed in this study, the
Administrative Document File Management Register, are openly available through
Japan's e-Gov portal (\url{https://administrative-doc.e-gov.go.jp/bsearch/list}). The
derived datasets and the analysis code generated during the study are available
from the corresponding author on reasonable request.

\backhead{Conflict of interest} NX Wanbishi Archives had no role in the design of the
study, the analysis, or the decision to publish. The authors declare no other
competing interests.

\backhead{License} \textcopyright\ The Authors 2026. Licensed under the Creative Commons
Attribution 4.0 International License (\url{https://creativecommons.org/licenses/by/4.0/}).


\begin{thebibliography}{99}
\small\raggedright

\bibitem[ANAO(2025)]{ANAO2025}
Australian National Audit Office (2025)
\textit{2024--25 Performance Audit Outcomes}. ANAO, Canberra.
\url{https://www.anao.gov.au/work/information/2024-25-performance-audit-outcomes}
Accessed 4~August 2026

\bibitem[Cabinet Office(2011)]{CabinetGuidelines2011}
Cabinet Office, Government of Japan (2011)
\textit{Gyōsei Bunsho no Kanri ni Kansuru Gaidorain}
[Guidelines on the Management of Administrative Documents].
Decision of the Prime Minister, 1~April 2011, with subsequent
revisions; major revision of 7~February 2022. Cited from the
consolidated text as last amended 14~February 2025, published at
\url{https://www8.cao.go.jp/chosei/koubun/hourei/kanri-gl.pdf}
(in Japanese)

\bibitem[Cabinet Office(2025)]{CabinetOfficeAnnualReport2024}
Cabinet Office, Government of Japan (2025)
\textit{Reiwa~Roku-nendo ni okeru Kōbunsho-tō no Kanri-tō no
Jōkyō ni tsuite} [Report on the Status of the Management of
Public Records and Archives in Fiscal Year 2024]. Cabinet Office,
Tokyo, December 2025. Published at
\url{https://www8.cao.go.jp/chosei/koubun/houkoku/pdf2024_houkoku.pdf}
(in Japanese)

\bibitem[Government of Japan(2001)]{Cabinet2001}
Government of Japan (2001)
\textit{Rekishi Shiryō to shite Jūyō na Kōbunsho-tō no Tekisetsu na
Hozon no tame ni Hitsuyō na Sochi ni tsuite}
[Measures Necessary for the Appropriate Preservation of Public
Records of Importance as Historical Materials]. Cabinet decision,
30~March 2001, giving effect to Article~15 of the National Archives
of Japan Act (Act No.~79 of 1999). (in Japanese)

\bibitem[Inter-Ministerial Liaison Conference(2000)]{Guidelines2000}
Inter-Ministerial Administrative Liaison Conference,
Government of Japan (2000)
\textit{Gyōsei Bunsho no Kanri Hōsaku ni Kansuru Gaidorain ni tsuite}
[Guidelines on Measures for the Management of Administrative
Documents]. Agreement of 25~February 2000, superseded by
\citet{CabinetGuidelines2011}. Published at
\url{https://www8.cao.go.jp/chosei/koubun/kako_kaigi/kako_guideline.pdf}
(in Japanese)

\bibitem[Public Records and Archives Management Commission(2016)]{Commission2016}
Public Records and Archives Management Commission (2016) Report on the review of the
Public Records and Archives Management Act five years after its entry
into force. Report of 23~March 2016. Cabinet Office, Tokyo. Published at
\url{https://www8.cao.go.jp/koubuniinkai/iinkaisai/honbun.pdf}
(in Japanese)

\bibitem[Cabinet Office(2020)]{CabinetOffice2020covid}
Cabinet Office, Public Records Management Division (2020) Points to note
on the arrangement and preservation of administrative document files
relating to the response to COVID-19. Notice Fuko No.~137,
28~May 2020. Published at
\url{https://www8.cao.go.jp/chosei/koubun/rekiren/tsuchi200528.pdf}
(in Japanese)

\bibitem[Cabinet Office(2024)]{CabinetOfficeJuyou2023}
Cabinet Office, Government of Japan (2024) Results of the selection of
``important policies'' by each administrative organ under the
Guidelines on the Management of Administrative Documents: fiscal
year 2023. Cabinet Office, Tokyo. Published at
\url{https://www8.cao.go.jp/chosei/koubun/juyouseisaku/reiwa5_juyouseisaku.pdf}.
The index page for the series, which also quotes the requirement in
Section~7 of the Guidelines, is at
\url{https://www8.cao.go.jp/chosei/koubun/juyouseisaku/juyouseisaku.html}
(in Japanese)

\bibitem[Cook(1992)]{Cook1992}
Cook T (1992) Mind over matter: towards a new theory of archival
appraisal. In: Craig BL (ed) \textit{The Archival Imagination:
Essays in Honour of Hugh A. Taylor}.
Association of Canadian Archivists, Ottawa, pp 38--70

\bibitem[Cook(2005)]{Cook2005}
Cook T (2005) Macroappraisal in theory and practice: origins,
characteristics, and implementation in Canada, 1950--2000.
\textit{Archival Science} 5:101--161

\bibitem[Cunningham and Oswald(2005)]{CunninghamOswald2005}
Cunningham A, Oswald R (2005) Some functions are more equal than
others: the development of a macroappraisal strategy for the
National Archives of Australia. \textit{Archival Science}
5:163--184

\bibitem[e-Gov(2026)]{eGov}
e-Gov portal of Japan (2026) \textit{Gyōsei Bunsho Fairu Kanribo}
[Administrative Document File Management Register]. Digital Agency
of Japan.
\url{https://administrative-doc.e-gov.go.jp/bsearch/list}
Accessed 23~May 2026 (in Japanese)

\bibitem[ISO 15489(2016)]{ISO15489}
ISO 15489-1:2016 (2016) \textit{Information and documentation ---
Records management --- Part 1: Concepts and principles}.
International Organization for Standardization, Geneva

\bibitem[ISO/TS 7538(2024)]{ISOTS7538}
ISO/TS 7538:2024 (2024) \textit{Information and documentation ---
Functional requirements for disposition of records}.
International Organization for Standardization, Geneva

\bibitem[Expert Conference(2008)]{Yushikisha2008}
Expert Conference on the Management of Public Records,
Government of Japan (2008)
\textit{Toki o Tsuranuku Kiroku to shite no Kōbunsho Kanri no
Arikata} [Final Report: The Management of
Public Records as Records that Span Time]. Report to the Minister for
Public Records Management, 4~November 2008; reprinted in
\textit{Ākaibuzu} 35:23--39. (in Japanese)

\bibitem[Ke et al.(2017)]{Ke2017}
Ke G, Meng Q, Finley T, Wang T, Chen W, Ma W, Ye Q, Liu T-Y (2017)
LightGBM: a highly efficient gradient boosting decision tree. In:
Advances in Neural Information Processing Systems, vol~30, pp
3146--3154

\bibitem[NARA(2024)]{NARA2024}
National Archives and Records Administration (2024)
\textit{Federal Agency Records Management Annual Report 2024}.
NARA, Washington, DC.
\url{https://www.archives.gov/records-mgmt/resources/reporting}
Accessed 4~August 2026

\bibitem[National Archives of Japan(2007)]{NAJ2007juyou}
National Archives of Japan (2007)
\textit{Tokutei no Kokusei-jō no Jūyō Jikō tō no Shitei oyobi Teikiteki
ni Sakusei sareru Bunsho no Ikan ni tsuite} [The designation
of specified matters of national importance and the transfer of
documents created periodically]. \textit{Ākaibuzu} [Archives]
29:56--63. Reproduces the Prime Minister's decision of 27~June 2007 and
the eight matters designated. Published at
\url{https://www.archives.go.jp/publication/archives/wp-content/uploads/2015/03/acv_29_p56.pdf}
(in Japanese)

\bibitem[National Archives of Japan(2025a)]{NAJNews44}
National Archives of Japan (2025a)
\textit{Kokuritsu Kōbunshokan Nyūsu} [National Archives of Japan
News], vol.~44. ISSN 2189-3136. Published at
\url{https://www.archives.go.jp/naj_news/pdf/kobunshokannews44.pdf}
(in Japanese)

\bibitem[National Archives of Japan(2025b)]{NAJ2025staff}
National Archives of Japan (2025b)
\textit{Reiwa 7.4.1 jōkin shokuin sū} [Regular staff numbers as of
1~April 2025], in
\textit{Futai-ketsugi jōkō ni taisuru taiō jōkyō} [Compliance
status with incidental resolutions]. Published at
\url{https://www.archives.go.jp/information/pdf/syokuinsuu_r7.pdf}
(in Japanese)

\bibitem[Public Records and Archives Management Act(2011)]{PRAMA2011}
Public Records and Archives Management Act (2011)
\textit{Kōbunsho-tō no Kanri ni Kansuru Hōritsu} [Public Records and
Archives Management Act], Act No.~66 of 2009 (Japan), in force since
April 2011 (in Japanese)

\end{thebibliography}
\end{document}


\maketitle

\begin{center}\small
Supplement to the article in \textit{Archival Science} 26, Article 43 (2026)\\
\url{https://doi.org/10.1007/s10502-026-09561-w}
\end{center}

\bigskip

\tableofcontents

\bigskip

\section{Scope of this document}\label{si:scope}

This document records the methodological detail of the main
text: data fields, mapping procedure, statistical formulas,
and classifier configuration. It does not contain analyses or
findings additional to those in the main text.

Section numbering follows the same order as the main text.
Throughout, $y_i \in \{0,1\}$ denotes the disposition outcome of
record~$i$, with $y_i = 1$ transfer and $y_i = 0$ disposal. The
analytic sample comprises the sixteen agencies of
Table~3 of \maintext, with $N = 111{,}209$ records. The
thirteen categories of Annex Table~1 that Annex Table~2 designates
for full transfer are denoted
$\mathcal{K}_{\mathrm{FT}}$.

\section{Data construction (\sect{3})}\label{si:data}

\subsection{Register fields used}\label{si:fields}

The fields used from each Register entry are listed in
Table~\ref{tab:si-fields}.

\begin{table}[!htbp]
\centering
\caption{Register fields used in the analysis.}\label{tab:si-fields}
\small
\begin{tabularx}{\textwidth}{lcX}
\toprule
Field & Type & Description \\
\midrule
\texttt{title}            & string  & Document title \\
\texttt{cat\_large}       & string  & Agency-specific large-category \\
\texttt{cat\_medium}      & string  & Agency-specific medium-category \\
\texttt{org\_name}        & string  & Holding agency, resolved from \texttt{ministry} and \texttt{ministry\_name\_raw} \\
\texttt{ministry}         & code    & Parent ministry code \\
\texttt{manager}          & string  & Section / office (document manager) \\
\texttt{creation\_date}   & string  & Creation date in the Register \\
\texttt{retention\_text}  & string  & Retention period as recorded \\
\texttt{disposition}      & code    & Disposition recorded for the file:
                                      transfer, disposal, or undecided \\
\texttt{media\_text}      & string  & Recording medium as recorded \\
\texttt{remarks}          & string  & Free-text notes; the original
                                      expiry date and the extension
                                      years are parsed from here
                                      (Section~\ref{si:downstream}) \\
\texttt{expiry\_date}      & string  & Date on which the retention
                                      period expires, as recorded \\
\bottomrule
\end{tabularx}
\end{table}

The holding agency \texttt{org\_name} is resolved from the raw
parent-ministry code and the raw ministry name by an internal
lookup table.
Creation year is parsed from \texttt{creation\_date} with support
for Western and Japanese-era dates; ambiguous or malformed dates
are coded as missing. Retention period is parsed from
\texttt{retention\_text} into either a numeric year value or one
of four special codes: \texttt{is\_permanent},
\texttt{is\_event\_based}, \texttt{is\_specific\_date},
\texttt{is\_expiry\_undefined}. The recording medium is
normalized to \{paper, electronic, microform, other, mixed\}.

The outcome $y$ is $1$ where the recorded disposition is transfer and
$0$ where it is disposal. Entries recorded as undecided are excluded
from all analyses that estimate disposition rates.

An extension of the retention period is a separate matter and is not
signaled by the disposition field. A file whose retention has been
extended still carries a disposition of transfer or disposal and is
present in the analytic sample; the extension is recorded in the
\texttt{remarks} field, together with the original expiry date
(Section~\ref{si:downstream}). Dates in \texttt{remarks} and in
\texttt{expiry\_date} are parsed in Western, Japanese-era and
slash-separated forms after NFKC normalization. \sect{4.2} partitions records by whether retention
has ended, and \sect{5.1} reports the share of each cohort that has
done so; no other analysis uses the distinction. Elsewhere an extension enters only through
the published retention period and the recorded expiry date, which are
the current ones: they are used as a control in the recording-medium
analysis (Section~\ref{si:media}) and as two features of the classifier
(Section~\ref{si:ml-features}), and in neither does the distinction
between the original and the extended period bear on the result. The
analyses of \sect{4.1}, \sect{5} and \sect{6.1} use neither field.

\subsection{How retrieval completeness is measured}\label{si:coverage}

Alongside the result list, the e-Gov portal reports how many files are
registered under each of an agency's document managers. Retrieval
completeness is the number of records the crawler recovered for the
agency divided by the number the portal reports across those document
managers. The thresholds of \sect{3.2} --- completeness of at least
$95\,\%$ and at least $1{,}500$ records recovered --- are applied to
this quantity.

\section{Category mapping (\sect{3.3})}\label{si:mapping}

The mapping is required in three analyses in \maintext: the
schedule-level gap together with the direct count of
recorded violations (Section~4.1); the recording-medium
analysis (Section~6.2); and the norm-violation detection task of
the classifier (Section~7.2). Each of these restricts attention to the
subset of records mapped to the thirteen full-transfer categories of
Annex Table~1. The variance decomposition, the shift-share
decomposition, the downstream gap, and the classifier's main task
of predicting recorded disposition use the agency-specific
\texttt{cat\_large} as recorded in the Register and are
independent of the mapping.

What the mapping establishes is the standardized category of Annex
Table~1 to which a record type answers. It does not establish that the
holding agency treated the file as recording the important
circumstances of that category's business, a question Annex
Table~1 leaves open and which the Register does not show.

Mapping is carried out at \texttt{cat\_large} granularity except for
thirty (agency, \texttt{cat\_large}) pairs whose large-category proved
internally heterogeneous, for which it is carried out at
\texttt{cat\_medium} granularity instead
(Section~\ref{si:llm}). Adding the medium-level mapping raises the
number of records in the full-transfer set from $7{,}936$ to
$8{,}405$, and changes the pooled observed transfer rate from $0.680$
to $0.648$; the direction of the shortfall, and its ordering across
the thirteen categories, are unchanged.

\subsection{LLM-assisted mapping procedure}\label{si:llm}

Each (agency, \texttt{cat\_large}) pair was assigned to one of
the twenty-two standardized categories of Annex Table~1 or to
\texttt{outside\_scope}. The assignment was produced by a large
language model (Claude Opus~4.7, Anthropic). The
prompt supplied (i) the formal definitions of the twenty-two standardized
categories (taken verbatim from the Cabinet Office Guidelines),
(ii) the agency name, (iii) the \texttt{cat\_large} label, (iv)
the distinct \texttt{cat\_medium} labels under that
\texttt{cat\_large}, and (v) the record count under the pair.
The model returned (i) one of $\{1,\dots,22\}$ or
\texttt{outside\_scope}, (ii) a stated reason, (iii) a confidence
label in \{\texttt{high}, \texttt{medium}, \texttt{low}\}, and
(iv) for \texttt{outside\_scope} pairs, the nearest in-scope
category as an integer in $\{0,\dots,22\}$.

For (agency, \texttt{cat\_large}) pairs whose \texttt{cat\_medium}
labels were not all consistent with a single standardized
category, the mapping was performed at the \texttt{cat\_medium}
level. The drilldown prompt followed the same structure as the
large-category prompt and added the first-pass large-category
assignment as a context anchor.

\subsection{Manual review}\label{si:validation}

The LLM output for every (agency, \texttt{cat\_large}) pair was
reviewed manually by the authors. The reviewer was presented with
the pair's agency name, \texttt{cat\_large}, the most frequent
\texttt{cat\_medium} labels under the pair, sample record titles,
the LLM's assignment, the LLM's stated reason, and the confidence
label, and entered either an acknowledgment or an alternative
assignment. The reviewed table is used in the analyses.

\subsection{Confidence filter}\label{si:conf}

The principal analyses use pairs with confidence \texttt{high} or
\texttt{medium}. The mapping table covers $2{,}131$ (agency,
large-category) pairs, of which $25$ ($1.2\,\%$) carry \texttt{low}
confidence and are excluded from the principal results. Not every
pair in the table is populated in the analytic sample; the count of
$2{,}074$ given in \sect{3.3} is of pairs that carry at least one
record there.

\section{Statistical methods}\label{si:stat}

\subsection{Disposition at the end of retention (\sect{4.2})}\label{si:downstream}

The Register gives three quantities that bear on timing: the
retention period, the date on which that period expires
(\texttt{expiry\_date}), and, where the period has been extended, the
original expiry date and the number of years granted, both recorded in
\texttt{remarks} in a fixed wording.

The retention period as published is the current one. Among the
$4{,}937$ files of the analytic sample whose remarks record an
original expiry, the year of creation plus the published retention
period matches the year of the \texttt{expiry\_date} column in
$82\,\%$ of cases and the original expiry in $1\,\%$; subtracting the
recorded extension years brings it to the original expiry in $80\,\%$.
Among files with no extension recorded, creation year plus retention
period matches the \texttt{expiry\_date} column in $92\,\%$ of cases.
The published period therefore already incorporates any extension, and
the original expiry has to be taken from \texttt{remarks} rather than
computed.

Accordingly, write $t_i$ for the fiscal year in which file~$i$ was
created, $E_i$ for the fiscal year in which its retention period
expires as the \texttt{expiry\_date} column records it, and $E^{0}_i$
for the fiscal year of the original expiry where \texttt{remarks}
records one and $E_i$ where it does not, so that $E^{0}_i \le E_i$. A
date falling in January to March is assigned to the preceding fiscal
year. The retention period originally set for the file is
$r_i = E^{0}_i - t_i$, and files are banded on $r_i$ rather than on the
published period.

The Register was collected in the opening months of fiscal 2026, so
fiscal 2025 is the last completed year, and the three states are
\begin{equation}
\mathrm{state}(i) =
\begin{cases}
\text{within retention} & E^{0}_i > 2025,\\[2pt]
\text{deferred}         & E^{0}_i \le 2025 < E_i,\\[2pt]
\text{retention ended}  & E_i \le 2025 .
\end{cases}
\end{equation}
Figure~3 of the main text reports the transfer rate of each state
within each band. In the 20-year band the three states hold $3{,}978$,
$46$ and $496$ files, transferring at $74\,\%$, $87\,\%$ and
$47\,\%$; in the 10-year band, $24{,}307$, $609$ and $7{,}103$ files
at $24\,\%$, $54\,\%$ and $32\,\%$.

Because the state of a file is fixed by its year of creation --- a file
with $r_i = r$ has reached the end of its retention if and only if it
was created in fiscal $2025-r$ or earlier --- the three states also
differ in the years in which their files were created, and \sect{5}
shows that this matters. Holding $r_i$ at a single value and comparing
files created within three years either side of $2025-r$ isolates the
state from the year of creation. At $r=30$ (cutoff fiscal 1995), 500
files created in 1993--1995 transfer at $49.6\,\%$ and 593 created in
1996--1998 at $50.1\,\%$; the difference is $+0.5$ percentage points, and
lies between $-1.4$ and $+6.7$ points for windows of two to five years.
At $r=20$ (cutoff 2005) the same window holds 70 and 60 files and the
estimate is unstable. At $r=10$ the cutoff is fiscal 2015, the break
year of \sect{5.2}, so the two effects are not separable; the observed
difference there, $-5$ to $-7$ points across windows, is of the sign and
size of the break itself.

The indefinite forms, event-based retentions and
``after-specified-date'' retentions are excluded throughout, since
their expiry is not fixed in advance. Files whose
$r_i$ falls outside 1 to 100 years, which arise from
malformed dates, are also excluded. The analytic sample for this
section is $N = 97{,}024$.

\subsection{Das Gupta shift-share decomposition (\sect{5.1})}
\label{si:shift-share}

Records are partitioned by year of creation into \emph{pre}
(year $\le 2010$) and \emph{post} (year $\ge 2011$). A cell~$c$
is defined as a (agency, \texttt{cat\_large}) combination. With
$n_c^{(t)}$ the record count of cell~$c$ in period $t$,
$w_c^{(t)} = n_c^{(t)} / \sum_{c'} n_{c'}^{(t)}$ the cell shares,
and $p_c^{(t)}$ the cell-level transfer rate, let
$\mathcal{C}_\cap = \mathcal{C}_0 \cap \mathcal{C}_1$,
$\mathcal{C}_\mathrm{entry} = \mathcal{C}_1 \setminus \mathcal{C}_0$,
$\mathcal{C}_\mathrm{exit}  = \mathcal{C}_0 \setminus \mathcal{C}_1$.
The symmetric (Das Gupta) decomposition is
\begin{align}
\mathrm{within}  &= \sum_{c \in \mathcal{C}_\cap}
   \tfrac{w_c^{(0)} + w_c^{(1)}}{2} \, (p_c^{(1)} - p_c^{(0)}),
   \label{eq:within}\\
\mathrm{between} &= \sum_{c \in \mathcal{C}_\cap}
   (w_c^{(1)} - w_c^{(0)}) \, \tfrac{p_c^{(0)} + p_c^{(1)}}{2},
   \label{eq:between}\\
\mathrm{entry}   &= \sum_{c \in \mathcal{C}_\mathrm{entry}}
   w_c^{(1)} \, p_c^{(1)},
   \label{eq:entry}\\
\mathrm{exit}    &= -\sum_{c \in \mathcal{C}_\mathrm{exit}}
   w_c^{(0)} \, p_c^{(0)}.
   \label{eq:exit}
\end{align}
The four components sum to $\Delta = \hat{p}^{(1)} - \hat{p}^{(0)}$
exactly.

For the within-component comparison referenced in \sect{5.2}, the
same decomposition was repeated with the cell defined as the
holding agency alone; the within component under that
specification is $-29.2$\,pp.

\subsection{Structural-break diagnostics (\sect{5.2})}\label{si:cp}

The Chow test at the 2010--2011 split is computed in
likelihood-ratio form on the record-level data. A logistic model
$\operatorname{logit} p = \alpha + \beta\,\mathrm{year}$ is fitted
once over all records pooled, and once separately over the records
created through 2010 and from 2011 ($n = 13{,}195$ and $98{,}013$;
the one record without a parsable creation year is excluded). The
statistic
\begin{equation}
\mathrm{LR} = 2\,(\ell_{\mathrm{pre}} + \ell_{\mathrm{post}}
              - \ell_{\mathrm{pooled}})
\end{equation}
is referred to $\chi^2_2$, the two separate fits having two
parameters more than the pooled fit. This gives the
$\chi^2_2 = 308$, $p < 0.001$ reported in the text.

Change-point detection on the annual transfer-rate series uses
PELT \citep{Killick2012} with penalties
$\beta \in \{0.1, 0.2, 0.3, 0.5, 1.0\}$ as a sensitivity sweep,
and binary segmentation \citep{Auger1989} as an independent
algorithm. The series used begins in 1990, earlier than the range
plotted in Figure~4 of \maintext.

The result is stable, and 2011 is not among the years returned.
Across the penalty sweep and under $\ell_1$, $\ell_2$ and
radial-basis cost functions, the years returned are drawn from
$\{1995, 2000, 2005, 2015, 2020\}$; wherever two breaks are
returned the pair is $\{2005, 2015\}$, and binary segmentation
returns $2005$ for one break and $\{2005, 2015\}$ for two.
Restricted to the range plotted in Figure~4 of \maintext\ (2005
onwards), the single $\ell_2$ break is 2015, where the annual rate
falls from a mean of $0.358$ to one of $0.189$. The earlier break at
2005 is consistent with \sect{5.1}, which notes that records created
before the plotted series began transfer at higher rates.

Computing the Chow statistic at candidate years other than the
legislative one points the same way: $\chi^2_2 = 448$ at 2015,
$399$ at 2005 and $308$ at 2011, all with $p < 0.001$. Splitting
the records at 2015 improves the fit more than splitting them at
the date the Act took effect.

Four of the five years the sweep returns are the years of creation at
which a standard retention period ends in the year the Register was
collected: $2025-30 = 1995$, $2025-20 = 2005$, $2025-10 = 2015$ and
$2025-5 = 2020$. \sect{5.2} takes this up.

\subsection{Retention period as a competing account of the 2011
change (\sect{5.1})}\label{si:band}

Table~\ref{tab:si-band} decomposes the change across the 2011 boundary
by the retention period the Register publishes, in place of the
agency-and-category combinations of \sect{5.1}. Bands are the six
standard lengths taken exactly, with every other period --- the
non-standard lengths, the perpetual forms and the entries whose period
cannot be parsed --- in one residual group, so that the weighted rates
reproduce the pre- and post-reform transfer rates of \sect{5.1}
exactly ($46.42\,\%$ and $19.77\,\%$, which \sect{5.1} rounds). The
between term is
$\sum_b (w_b^{\mathrm{post}} - w_b^{\mathrm{pre}})\, r_b^{\mathrm{pre}}$
and the within term
$\sum_b w_b^{\mathrm{post}} (r_b^{\mathrm{post}} - r_b^{\mathrm{pre}})$;
they sum to the observed change.

\begin{table}[!htbp]
\centering
\caption{The 2011 change decomposed by retention period. $w$ is the
share of each period's records in the cohort, $r$ the transfer rate
within it. Between $-17.5$, within $-9.2$, total $-26.7$ points.}
\label{tab:si-band}
\small
\setlength{\tabcolsep}{7pt}
\begin{tabular}{lrrrrrr}
\toprule
Retention & $w^{\mathrm{pre}}$ & $w^{\mathrm{post}}$
          & $r^{\mathrm{pre}}$ & $r^{\mathrm{post}}$
          & $n^{\mathrm{pre}}$ & $n^{\mathrm{post}}$ \\
\midrule
1 year   & $0.6\,\%$  & $2.2\,\%$  & $4.1\,\%$  & $4.9\,\%$  & $74$      & $2{,}165$  \\
3 years  & $1.5\,\%$  & $7.9\,\%$  & $5.7\,\%$  & $3.3\,\%$  & $193$     & $7{,}729$  \\
5 years  & $9.6\,\%$  & $41.5\,\%$ & $17.3\,\%$ & $8.9\,\%$  & $1{,}269$ & $40{,}639$ \\
10 years & $16.7\,\%$ & $31.4\,\%$ & $38.0\,\%$ & $24.8\,\%$ & $2{,}197$ & $30{,}755$ \\
20 years & $3.8\,\%$  & $3.4\,\%$  & $74.3\,\%$ & $89.5\,\%$ & $502$     & $3{,}300$  \\
30 years & $56.3\,\%$ & $6.7\,\%$  & $53.6\,\%$ & $59.7\,\%$ & $7{,}432$ & $6{,}559$  \\
other    & $11.6\,\%$ & $7.0\,\%$  & $45.9\,\%$ & $13.1\,\%$ & $1{,}528$ & $6{,}866$  \\
\bottomrule
\end{tabular}
\end{table}

A file with retention $r$ created in fiscal year $t$ reaches the end of
that period at the close of fiscal $t+r$, so with the Register
collected in the opening months of fiscal 2026 a file is past expiry
when $t + r \le 2025$. Taking each cohort entire --- $13{,}195$ records
before the boundary and $98{,}013$ after, with the forms not stated in
years counted as not yet expired --- $41.7\,\%$ of the pre-reform
records have passed expiry against $30.2\,\%$ of the post-reform ones,
and within the pre-reform cohort the proportion is all of the five- and
ten-year files against $15.0\,\%$ of the thirty-year ones.

Restricting the two long bands to the years of creation for which
expiry cannot yet have been reached gives a comparison the shedding of
the Register cannot produce: at thirty years, records created from fiscal 1996 transfer
at $55.2\,\%$ before the boundary ($n = 6{,}314$) and $59.7\,\%$ after
($n = 6{,}559$, the whole post-reform band); at twenty years, records
created from fiscal 2006 transfer at $75.3\,\%$ before ($n = 271$) and
$89.5\,\%$ after ($n = 3{,}300$). In the two bands whose earlier
records have all passed expiry the movement is the other way:
$17.3\,\%$ to $8.9\,\%$ at five years and $38.0\,\%$ to $24.8\,\%$ at
ten. Those two comparisons are drawn from the expired records that
remain on the Register rather than from a complete pre-reform cohort,
and \sect{5.2} says what follows.

The same decomposition restricted to the 189 (agency, large-category)
combinations that carry records on both sides of the boundary gives
$w^{\mathrm{pre}}$ and $w^{\mathrm{post}}$ of $54.2\,\%$ and
$8.1\,\%$ at thirty years, $17.8\,\%$ and $28.3\,\%$ at ten, and
$10.2\,\%$ and $41.0\,\%$ at five, on $12{,}108$ and $30{,}571$
records; the share at twenty years or more falls from $65.6\,\%$ to
$14.5\,\%$ and the transfer rate from $47.7\,\%$ to $20.8\,\%$. Of
the thirty-two of those combinations with at least twenty records on
each side, sixteen carry the same modal retention period before and
after; of the sixteen that do not, fourteen move to a shorter period
(eight from thirty years to ten, two from thirty to five, two from ten
to five, two from thirty to twenty), one moves to a longer, and one
from a period not stated in years to thirty.

\subsection{Variance decomposition (\sect{6.1})}\label{si:var}

\subsubsection{Frequentist 4-level decomposition}\label{si:var-freq}

The disposition variable is observed on records nested as
$\text{record} \to \text{agency} \to \text{parent ministry}$ and
$\text{record} \to \texttt{cat\_large}$. The four-level
decomposition is
\begin{equation}
\mathrm{Var}(y) = \sigma^2_\mathrm{pm} +
                  \sigma^2_\mathrm{org} +
                  \sigma^2_\mathrm{cat} +
                  \sigma^2_\mathrm{rec},
\end{equation}
with the three grouping-level components estimated as the
weighted between-group variances of group means and the
record-level term equal to the Bernoulli residual variance
$\bar{p}(1-\bar{p})$. Shares are
$\mathrm{ICC}_g = \sigma^2_g / \sum_{g'} \sigma^2_{g'}$. The
$95\,\%$ intervals in Figure~6 of \maintext\ are percentile
intervals from $200$ nonparametric bootstrap resamples of the
records.

\subsubsection{Bayesian multilevel model}\label{si:var-bayes}

The Bayesian counterpart used as a robustness check is
\begin{align}
y_i &\sim \mathrm{Bernoulli}(p_i),
\nonumber\\
\mathrm{logit}(p_i) &= \alpha +
  u_{\mathrm{pm}[i]} + u_{\mathrm{org}[i]} + u_{\mathrm{cat}[i]},
\nonumber\\
u_g &\sim \mathcal{N}(0, \sigma^2_g)
  \;\; \text{for } g \in \{\mathrm{pm}, \mathrm{org},
  \mathrm{cat}\},
\nonumber\\
\alpha &\sim \mathcal{N}(0, 2.5^2),
\quad
\sigma_g \sim \mathrm{HalfNormal}(s).
\label{eq:bayes-vardecomp}
\end{align}
The record-level term on the logit scale is the fixed logistic
residual $\pi^2/3$:
\begin{equation}
\mathrm{ICC}_g = \frac{\sigma^2_g}
                      {\sigma^2_\mathrm{pm} +
                       \sigma^2_\mathrm{org} +
                       \sigma^2_\mathrm{cat} +
                       \pi^2/3}.
\end{equation}
Fitting was by NUTS (PyMC, via bambi) with non-centered
parameterization, $4$ chains, $1{,}500$ tuning steps, $2{,}000$
post-tuning draws per chain, target acceptance $0.99$, maximum
tree depth $12$. Convergence was verified by $\hat{R} < 1.01$ on
all parameters and effective sample size above $400$ on the
$\sigma$-parameters; no divergences were reported.

Posterior medians and $95\,\%$ HDI at the principal prior scale
$s = 1.0$ are
\[
\begin{aligned}
\mathrm{ICC}_\mathrm{cat} &= 0.820 \;
  [0.770, 0.847], &
\mathrm{ICC}_\mathrm{org} &= 0.032 \;
  [0.015, 0.075], \\
\mathrm{ICC}_\mathrm{pm}  &= 0.003 \;
  [0.000, 0.045], &
\mathrm{ICC}_\mathrm{rec} &= 0.139 \;
  [0.123, 0.155].
\end{aligned}
\]

\subsubsection{Prior sensitivity}\label{si:var-prior}

The model was refitted with prior scales $s \in \{1.0, 2.5, 5.0\}$.
Posterior summaries are in Table~\ref{tab:si-bayes-priors}.

\begin{table}[!htbp]
\centering
\caption{Posterior summaries under three HalfNormal prior scales
on the group standard deviations. Values are posterior medians
with $95\,\%$ HDI in brackets.}
\label{tab:si-bayes-priors}
\small
\setlength{\tabcolsep}{6pt}
\begin{tabular}{lccc}
\toprule
Quantity & $s = 1.0$ & $s = 2.5$ & $s = 5.0$ \\
\midrule
$\mathrm{ICC}_\mathrm{cat}$
   & $0.820\;[0.770, 0.847]$ & $0.823\;[0.761, 0.852]$ & $0.823\;[0.754, 0.852]$ \\
$\mathrm{ICC}_\mathrm{org}$
   & $0.032\;[0.015, 0.075]$ & $0.033\;[0.014, 0.083]$ & $0.034\;[0.015, 0.086]$ \\
$\mathrm{ICC}_\mathrm{pm}$
   & $0.003\;[0.000, 0.045]$ & $0.004\;[0.000, 0.058]$ & $0.004\;[0.000, 0.063]$ \\
$\mathrm{ICC}_\mathrm{rec}$
   & $0.139\;[0.123, 0.155]$ & $0.133\;[0.117, 0.150]$ & $0.132\;[0.116, 0.149]$ \\
$P(\sigma^2_\mathrm{cat} > \sigma^2_\mathrm{org})$
   & $1.000$ & $1.000$ & $1.000$ \\
$P(\sigma^2_\mathrm{cat} > 10\,\sigma^2_\mathrm{org})$
   & $0.980$ & $0.966$ & $0.961$ \\
\bottomrule
\end{tabular}
\end{table}

\subsection{Recording-medium analysis (\sect{6.2})}\label{si:media}

Records are restricted to expected-transfer records (defined in
\sect{6.2}), recorded as either paper-only or electronic-only;
mixed and ``other'' media are excluded.

The Cochran--Mantel--Haenszel pooled estimator stratifies by year
of creation:
\begin{equation}
\mathrm{OR}_\mathrm{MH} =
\frac{\sum_t a_t d_t / n_t}{\sum_t b_t c_t / n_t},
\end{equation}
with $(a_t, b_t, c_t, d_t)$ the four cells of the $2 \times 2$
table in year $t$ and $n_t$ the stratum total. Confidence
intervals are computed on the log-OR scale at the asymptotic
$95\,\%$ level.

The retention band used as a control below is formed on the retention
period as published, which for a file whose period has been extended is
the extended one; $5.7\,\%$ of the analytic sample carries a
non-standard period on that account.

The fixed-effects logistic specification is
\begin{equation}
\mathrm{logit}\, \mathrm{Pr}(\mathrm{disposed}_i = 1) =
  \beta_0 + \beta_\mathrm{paper} \mathrm{paper}_i +
  \gamma_{t(i)} + \delta_{r(i)} +
  \zeta_{k(i)} + \eta_{a(i)},
\end{equation}
with $\gamma, \delta, \zeta, \eta$ fixed effects for year,
retention band, standardized category, and holding agency.

The Bayesian partial-pooling specification adds an
agency-varying medium coefficient:
\begin{align}
\mathrm{logit}(\pi_i) &= \beta_0 +
  \beta_{a(i)} \mathrm{paper}_i + \gamma_{t(i)} + \delta_{r(i)}
  + \zeta_{k(i)} + \eta_{a(i)},
\nonumber\\
\beta_a &\sim \mathcal{N}(\mu_\beta, \tau_\beta^2),
\quad
\mu_\beta \sim \mathcal{N}(0, 2.5^2),
\quad
\tau_\beta \sim \mathrm{HalfNormal}(1.0).
\end{align}
The forest plot in Figure~7 of \maintext\ shows the agency-level
posteriors. Three agencies are omitted from this plot for
sample-size reasons: the Central Labour Relations Commission
($n = 4$ in the paper-electronic subsample), the Japan Transport
Safety Board ($n = 1$), and the Small and Medium Enterprise
Agency ($n = 0$).

\section{Machine-learning classifier (\sect{7})}\label{si:ml}

\subsection{Feature construction}\label{si:ml-features}

The feature matrix is the concatenation of the following groups:
\begin{enumerate}[label=(\arabic*),leftmargin=*]
\item Character $n$-gram TF--IDF on \texttt{title}, with
$n \in \{2, 3\}$, minimum document frequency $5$, maximum
$5{,}000$ features (scikit-learn \texttt{TfidfVectorizer},
analyzer \texttt{char\_wb}).
\item Character $n$-gram TF--IDF on the concatenation of
\texttt{cat\_large} and \texttt{cat\_medium}, with $n \in \{2,
3\}$, minimum document frequency $3$, maximum $2{,}000$ features.
\item Where a morphological tokenizer is available (fugashi,
MeCab, or Sudachi), word-level unigram and adjacent-bigram
TF--IDF features with maximum $3{,}000$ features.
\item Numeric and binary record-level features: retention period
in years, remaining time to expiry, and four binary flags
(\texttt{is\_permanent}, \texttt{is\_event\_based},
\texttt{is\_specific\_date}, \texttt{is\_expiry\_undefined}).
Records with undefined expiry carry \texttt{remaining} $= -99$
together with the corresponding flag. \texttt{remaining} is the
expiry year the Register records less the year of analysis, so for a
file whose period has been extended it is measured against the extended
expiry (Section~\ref{si:downstream}); it is a continuous feature and
not the three-state classification used there. The retention period
entering the same group is likewise the period as published. The ablation of
Table~\ref{tab:si-ml-ablation} shows that removing the retention and
remaining-time group leaves macro-F1 unchanged, so this choice does
not bear on the reported performance.
\item One-hot encodings of the recording medium and the holding
agency.
\end{enumerate}
For the expanding-window evaluation in
Section~\ref{si:ml-cv}, target encoding of agency, \texttt{cat\_large}, and retention
band is added per fold, computed from training records only with
Bayesian smoothing $\alpha = 10$.

\subsection{LightGBM configuration}\label{si:ml-config}

The classifier is LightGBM \citep{Ke2017} with the configuration
in Table~\ref{tab:si-ml-config}.

\begin{table}[!htbp]
\centering
\caption{LightGBM configuration. The same configuration is used
for both tasks.}\label{tab:si-ml-config}
\small
\begin{tabular}{ll}
\toprule
Parameter & Value \\
\midrule
\texttt{n\_estimators} (cap)        & $2{,}000$ \\
\texttt{learning\_rate}             & $0.03$ \\
\texttt{num\_leaves}                & $63$ \\
\texttt{min\_child\_samples}        & $40$ \\
\texttt{subsample}                  & $0.8$ (frequency $1$) \\
\texttt{colsample\_bytree}          & $0.8$ \\
\texttt{reg\_alpha}                 & $0.5$ \\
\texttt{reg\_lambda}                & $0.5$ \\
\texttt{scale\_pos\_weight}         & $n_\mathrm{neg}/n_\mathrm{pos}$ (training fold) \\
\texttt{early\_stopping\_rounds}    & $50$ \\
\texttt{random\_state}              & $42$ \\
\bottomrule
\end{tabular}
\end{table}

The training pool is internally split, stratified by outcome,
into $70\,\%$ for fitting, $15\,\%$ for early stopping, and
$15\,\%$ for isotonic-regression probability calibration
\citep{Niculescu2005}. The held-out test set is touched only at
the final prediction step. If the training pool is too small to
support the three-way split, the calibrate split is dropped at
$n < 200$ training records and the early-stop split at $n < 100$.
No hyperparameter search was performed.

\subsection{Train/test split}\label{si:ml-split}

For both tasks reported in \maintext, the temporal split is:
\begin{itemize}
\item Task~1 (predicting recorded disposition): training pool
$= 82{,}535$ records created in 2022 or earlier; held-out test
$= 28{,}674$ records created in 2023 or later.
\item Task~2 (identifying norm violations within
$\mathcal{K}_{\mathrm{FT}}$): training pool $= 6{,}391$;
held-out test $= 2{,}014$, of which $722$ are recorded
violations.
\end{itemize}

The one record in the analytic sample whose creation year cannot be
parsed is placed on the training side of every split; the training
counts here and in Table~\ref{tab:si-ml-cv} therefore exceed the count
of records with a parsed year at or before the threshold by one.

\subsection{Additional metrics}\label{si:ml-metrics}

Table~\ref{tab:si-ml-metrics} reports metrics not shown in the
main text. The positive class for Task~1 is the recorded
\textit{transfer} ($y=1$); for Task~2 it is the recorded
\textit{disposal} of a record in a full-transfer category (the
norm violation).

\begin{table}[!htbp]
\centering
\caption{Additional held-out performance metrics for the two
classification tasks (cutoff $T = 2022$ fold). Accuracy and AUC
are reproduced from the classifier table of \sect{7.2} for
reference.}
\label{tab:si-ml-metrics}
\small
\begin{tabular}{lcc}
\toprule
Metric                                  & Task~1     & Task~2 \\
\midrule
Accuracy                                & $0.946$    & $0.874$ \\
Area under the ROC curve                & $0.973$    & $0.938$ \\
Macro-F$_1$                             & $0.894$    & $0.853$ \\
Balanced accuracy                       & $0.887$    & $0.834$ \\
Precision (positive class)              & $0.837$    & $0.940$ \\
Recall (positive class)                 & $0.802$    & $0.693$ \\
Area under the precision-recall curve   & $0.876$    & $0.900$ \\
Brier score                             & $0.042$    & $0.089$ \\
Expected calibration error              & ---        & $0.006$ \\
\bottomrule
\end{tabular}
\end{table}

\subsection{Per-agency accuracy}\label{si:ml-by-org}

Table~\ref{tab:si-ml-per-org} reports Task~1 accuracy by holding
agency, on the out-of-sample predictions of the
expanding-window evaluation (Section~\ref{si:ml-cv}).

\begin{table}[!htbp]
\centering
\caption{Task~1 accuracy by holding agency, on the out-of-sample
predictions of the expanding-window evaluation. Agencies are
listed in descending order of out-of-sample record count.}
\label{tab:si-ml-per-org}
\small
\begin{tabular}{lrr}
\toprule
Holding agency & $n$ & Accuracy \\
\midrule
Consumer Affairs Agency                        & $13{,}402$ & $0.929$ \\
Japan Fair Trade Commission                    & $13{,}021$ & $0.971$ \\
Agency for Natural Resources and Energy        & $11{,}514$ & $0.844$ \\
Japan Transport Safety Board                   & $\phantom{0}9{,}863$ & $0.904$ \\
Children and Families Agency                   & $\phantom{0}7{,}769$ & $0.868$ \\
Japan Patent Office                            & $\phantom{0}7{,}409$ & $0.932$ \\
Small and Medium Enterprise Agency             & $\phantom{0}5{,}144$ & $0.877$ \\
Digital Agency                                 & $\phantom{0}5{,}097$ & $0.914$ \\
Fire and Disaster Management Agency            & $\phantom{0}4{,}517$ & $0.908$ \\
Japan Sports Agency                            & $\phantom{0}4{,}358$ & $0.912$ \\
Reconstruction Agency                          & $\phantom{0}4{,}085$ & $0.830$ \\
Japan Tourism Agency                           & $\phantom{0}4{,}019$ & $0.880$ \\
Central Labour Relations Commission            & $\phantom{0}2{,}771$ & $0.905$ \\
Personal Information Protection Commission     & $\phantom{0}2{,}201$ & $0.935$ \\
Casino Regulatory Commission                   & $\phantom{0}1{,}527$ & $0.936$ \\
Environmental Disputes Coordination Commission & $\phantom{0}1{,}316$ & $0.896$ \\
\bottomrule
\end{tabular}
\end{table}

\subsection{Expanding-window evaluation}\label{si:ml-cv}

The principal results in \sect{7} use the single temporal split
(train $\le 2022$, test $\ge 2023$). The classifier was also
evaluated at five successive cutoffs $T$, with an expanding
training window (records created in year $\le T$) and a five-year
evaluation window (records created in years $T+1$ through
$T+5$). The cutoff $T = 2022$ row reproduces the main-text
figures.

\begin{table}[!htbp]
\centering
\caption{Expanding-window evaluation of the LightGBM classifier
for Task~1.}
\label{tab:si-ml-cv}
\small
\setlength{\tabcolsep}{8pt}
\begin{tabular}{rrrrrr}
\toprule
$T$    & $n_\mathrm{train}$ & $n_\mathrm{test}$ & Accuracy & Macro-F$_1$ & AUC \\
\midrule
$2010$ & $13{,}196$ & $13{,}705$ & $0.751$ & $0.723$ & $0.810$ \\
$2015$ & $26{,}901$ & $32{,}929$ & $0.888$ & $0.835$ & $0.929$ \\
$2018$ & $43{,}437$ & $51{,}471$ & $0.911$ & $0.835$ & $0.929$ \\
$2020$ & $59{,}830$ & $51{,}144$ & $0.936$ & $0.877$ & $0.955$ \\
$2022$ & $82{,}535$ & $28{,}674$ & $0.946$ & $0.894$ & $0.973$ \\
\bottomrule
\end{tabular}
\end{table}

\subsection{Feature ablation}\label{si:ml-ablation}

Table~\ref{tab:si-ml-ablation} reports feature ablation, retraining
the classifier with each feature group removed in turn, under both
evaluation designs: the expanding-window temporal split of
Section~\ref{si:ml-cv}, which respects the order of years as the
results in \sect{7} do, and, for comparison, stratified random 5-fold
cross-validation, which takes no account of the year of creation.

The comparison is within a column, against that column's baseline. The
levels are not comparable across columns, and the ablation is fitted
without the probability calibration used elsewhere, so its temporal
baseline does not reproduce Table~\ref{tab:si-ml-cv}.

So read, the two designs agree: the category labels are the only group
whose removal costs anything, and the cost is the same to the third
decimal either way.

\begin{table}[!htbp]
\centering
\caption{Macro-F$_1$ when each feature group is removed and the model
is retrained, under the temporal split and under random 5-fold
cross-validation. Each $\Delta$ is measured against the baseline of
its own column.}
\label{tab:si-ml-ablation}
\small
\setlength{\tabcolsep}{7pt}
\begin{tabular}{lcccc}
\toprule
Feature group removed & Temporal & $\Delta$ & Random CV & $\Delta$ \\
\midrule
None (baseline)                                    & $0.8538$ & ---       & $0.9449$ & ---       \\
Category text (\texttt{cat\_large} + \texttt{cat\_medium})
                                                   & $0.8395$ & $-0.0143$ & $0.9306$ & $-0.0144$ \\
Title text                                         & $0.8554$ & $+0.0016$ & $0.9447$ & $-0.0002$ \\
Retention period and remaining time                & $0.8533$ & $-0.0005$ & $0.9441$ & $-0.0008$ \\
Recording medium one-hot                           & $0.8552$ & $+0.0014$ & $0.9446$ & $-0.0003$ \\
Holding agency one-hot                             & $0.8524$ & $-0.0013$ & $0.9443$ & $-0.0007$ \\
\bottomrule
\end{tabular}
\end{table}

The temporal figures are means over the five cutoffs of
Table~\ref{tab:si-ml-cv}, weighted by the number of records in each
evaluation window: $177{,}923$ evaluations over the $98{,}013$
records created in 2011 or later, which is the union of the five
evaluation windows,
records falling in overlapping windows being evaluated more than once.

\section{Software environment}\label{si:availability}

Analyses were carried out in Python with NumPy, pandas, and
scikit-learn for data handling and feature construction; LightGBM
\citep{Ke2017} for the gradient-boosted classifier; statsmodels
for the Cochran--Mantel--Haenszel estimator and the fixed-effects
logistic regression; PyMC with bambi for the Bayesian multilevel
models, and arviz for posterior diagnostics. The crawler was
implemented using Selenium with Chrome in headless mode.
Numerical results from the classifier are deterministic given
the training data and a fixed random seed; the Bayesian models
are deterministic given the same seed for the HMC sampler.